\documentclass[a4paper]{article}
\usepackage[T1]{fontenc}
\usepackage{microtype}
\usepackage[left=1.2in,right=1.2in,top=1in,bottom=1in]{geometry}
\usepackage{amsmath,amssymb,amsthm,mathtools}

\DeclarePairedDelimiter{\norm}{\lVert}{\rVert}
\usepackage{interval}
\intervalconfig{soft open fences}
\usepackage{booktabs}
\usepackage[numbers,sort&compress]{natbib}
\usepackage[colorlinks=true,allcolors=blue]{hyperref}
\usepackage{xcolor}
\newcommand{\doi}[1]{doi: \href{https://doi.org/#1}{\nolinkurl{#1}}}
\theoremstyle{plain}
\newtheorem{theorem}{Theorem}[section]
\newtheorem{lemma}[theorem]{Lemma}
\newtheorem{corollary}[theorem]{Corollary}
\newtheorem{proposition}[theorem]{Proposition}
\theoremstyle{definition}

\theoremstyle{remark}
\newtheorem{remark}[theorem]{Remark}
\numberwithin{equation}{section}

\newcommand{\SLD}{\mathrm{SLD}}
\newcommand{\near}{\mathrm{near}}
\newcommand{\raw}{\mathrm{raw}}
\newcommand{\HS}{\mathrm{HS}}

\title{Volume-Independent Strong Convexity of\\ Quantum Log-Partition Functions}
\author{Zhengfeng Ji\thanks{Department of Computer Science and Technology,
  Tsinghua University, Beijing, China.
  Email:
  \href{mailto:jizhengfeng@tsinghua.edu.cn}%
  {\nolinkurl{jizhengfeng@tsinghua.edu.cn}};
  \href{mailto:wangweil21@mails.tsinghua.edu.cn}%
  {\nolinkurl{wangweil21@mails.tsinghua.edu.cn}}.}
\and Weiliang Wang\footnotemark[1]}
\date{}

\begin{document}
\maketitle

\begin{abstract}
  The Hessian of the quantum log-partition function $\log Z_\beta(\mu)$
  with respect to the interaction coefficients equals $\beta$ times the
  static susceptibility matrix of a Gibbs state and governs its linear
  thermal response.
  In noncommuting spin systems, volume-independent strong convexity (a
  uniform positive lower bound on the Hessian) was previously known only at
  high temperatures or for finite-range Pauli chains.
  For finite-range spin Hamiltonians in any fixed lattice dimension, we
  prove $\nabla_\mu^2\log Z_\beta(\mu)\succeq\beta^2e^{-O(1+\beta)}I$ for
  every inverse temperature $\beta>0$ under standard assumptions on the
  local interactions.
  Thus the response to any unit perturbation of the coupling vector stays
  uniformly bounded away from zero as the volume grows, even in systems with
  long-range thermal correlations.
  To establish this bound without assuming clustering of Gibbs
  correlations, we introduce a gradient interpolation framework in the
  Gelfand--Naimark--Segal (GNS) inner product that separates local
  sensitivity from spatial summability.
  The key ingredient is a family of commutator gradients built from
  spectrally filtered local observables that are quasi-local together with
  their GNS adjoints.
  As consequences for quantum information geometry, we derive
  volume-independent lower bounds on quantum relative entropy and the
  symmetric logarithmic derivative quantum Fisher information, and
  establish global Lipschitz stability of the inverse Gibbs expectation map.
  For maximum-entropy inference, we improve the sample guarantees for
  Hamiltonian learning and sharpen the local convergence analysis of
  quantum iterative scaling and gradient descent.

\end{abstract}

\section{Introduction}\label{sec:intro}
The response of a quantum many-body system in thermal equilibrium to
perturbations of its interactions is a basic structural property of the
Gibbs state.
For a local Hamiltonian $H(\mu)=\sum_{a=1}^m \mu_a E_a$ at inverse
temperature $\beta>0$, the equilibrium expectations
\begin{equation*}
  e_a(\mu)=\operatorname{Tr}(\rho_\mu E_a)
  =-\beta^{-1}\partial_{\mu_a}\log Z_\beta(\mu)
\end{equation*}
vary with the interaction coefficients according to the static
susceptibility matrix
\begin{equation}\label{eq:intro-susceptibility}
  \chi_{ab}(\mu)
  =-\frac{\partial e_a(\mu)}{\partial\mu_b}
  =\frac{1}{\beta}\frac{\partial^2\log Z_\beta(\mu)}
    {\partial\mu_a\partial\mu_b}.
\end{equation}
Equivalently, $\nabla_\mu^2\log Z_\beta(\mu)=\beta\chi(\mu)$ is $\beta^2$
times the Bogoliubov--Kubo--Mori (BKM) covariance matrix of the interaction
terms, or the BKM information metric of the Gibbs family~\cite{PT93}.
A volume-independent positive lower bound on the smallest eigenvalue of
$\nabla_\mu^2\log Z_\beta(\mu)$ (strong convexity of the log-partition
function) therefore expresses a fundamental physical stability property
of quantum Gibbs states.
It ensures that increasing the system size alone cannot make the
equilibrium state arbitrarily insensitive to perturbations in any
direction.

At high temperatures, thermal correlations are typically short-ranged,
and volume-independent curvature lower bounds are known for broad
classes of local Hamiltonians~\cite{HKT}.
At lower temperatures, however, collective effects can give rise to
long-range correlations and even divergent susceptibilities.
A natural question is whether the smallest eigenvalue of $\chi(\mu)$
still admits a volume-independent positive lower bound at every fixed
$\beta>0$, even in the presence of long-range thermal correlations.
Such a uniform susceptibility bound controls the information geometry of
the Gibbs family and ensures stable parameter recovery from local
expectation values, a central problem in maximum-entropy Hamiltonian
inference~\cite{JaynesI,JaynesII,AAKS}.

At the technical level, the central problem is to lower-bound the thermal
variance of a sum of local observables in terms of its interaction
coefficients, uniformly in the system size.
Such a variance bound implies strong convexity of the log-partition
function via the Falk--Bruch inequality between thermal variance and BKM
covariance.
The challenge is to preserve the contributions of all local terms when
passing from a global observable to quantities that can be controlled
locally, without assuming correlation decay.

Anshu, Arunachalam, Kuwahara, and Soleimanifar~\cite{AAKS} developed a
global-to-local reduction that extracts a single local witness to the
variance at arbitrary fixed inverse temperature $\beta>0$.
For a coefficient vector $v\in\mathbb R^m$, their bound is expressed
through $\norm{v}_\infty^2$ and carries a super-exponential temperature factor
$e^{-O(\beta^c)}$ ($c>1$)~\cite[Supplementary Information]{AAKS}.
Converting it to a bound in $\norm{v}_2^2$ introduces a volume factor $1/m$.
A volume-independent estimate therefore calls for a way to combine the
local sensitivity of all sites first and then to bound the variance from
below by the combined quantity in a single inequality.

At arbitrary positive temperatures, volume-independent lower bounds
on the log-partition Hessian have been established for two important
classes of Hamiltonians.
For commuting local Hamiltonians, Rouz\'e and Stilck
Fran\c{c}a~\cite[Proposition~F.1]{RF} exploited commutativity to
generalize classical conditional-independence arguments.
For finite-range Pauli chains, Kim and
Garc\'{\i}a-Pintos~\cite[Theorem~S5]{KGP} exploited exponential
clustering of thermal correlations to control the error from
localizing the variance to overlapping intervals.
Our result extends these volume-independent bounds to noncommuting
finite-range Hamiltonians in any fixed lattice dimension, without
assuming decay of thermal correlations.

The dependence of convexity on system size and temperature has also been
studied from different perspectives.
In the thermodynamic limit, Griffiths and Ruelle~\cite{GR71} proved that
the pressure is a strictly convex function of translation-invariant
interactions for classical and quantum lattice systems.
This convexity is qualitative.
Quantitative strong convexity of the pressure was later established for
classical lattice systems by Dobrushin and Nakhapetyan~\cite{DN74} and
for classical spin lattice systems by Nakhapetyan~\cite{Nak97}.
Table~\ref{tab:curvature-comparison} summarizes these quantitative
strong convexity lower bounds alongside our main result
(Theorem~\ref{thm:main}).

\begin{table}[t]
  \centering
  \small
  \setlength{\tabcolsep}{5pt}
  \caption{Quantitative lower bounds on the curvature of the
    log-partition function $\log Z_\beta(\mu)$ (or infinite-volume
    pressure) for local spin Hamiltonians.
    The lattice dimension in Theorem~\ref{thm:main} is arbitrary but fixed.
    The constants $c,C,c_1>0$ and $c_2>1$ depend on the model.
    In Ref.~\cite[Proposition~F.1]{RF}, the bound contains a factor
    $1-c(\beta)^2$. Lemma~F.2 of that work shows that $c(\beta)<1$
    but does not quantify how this factor varies with $\beta$.%
    \label{tab:curvature-comparison}}
  \begin{tabular}{@{}lllll@{}}
    \toprule
    Reference & Model class & Regime & Volume & $\beta$ dependence \\
    \midrule
    Refs.~\cite{DN74,Nak97}
      & \begin{tabular}[c]{@{}l@{}}
          Classical lattice\\(thermodynamic limit)
        \end{tabular}
      & All $\beta>0$ & Uniform & Implicit \\
    Ref.~\cite{AAKS} & Noncommuting lattice
      & All $\beta>0$ & $m^{-1}$ & $\beta^{c_1}e^{-O(\beta^{c_2})}$ \\
    Ref.~\cite{HKT} & Noncommuting bounded-degree
      & $\beta<\beta_c$ & Uniform & $\beta^2/2$ \\
    Ref.~\cite{RF} & Commuting local
      & All $\beta>0$ & Uniform & Partially implicit \\
    Ref.~\cite{KGP} & Noncommuting Pauli chains
      & All $\beta>0$ & Uniform & $c\beta^2e^{-C\beta}$ \\
    Theorem~\ref{thm:main} & Noncommuting lattice
      & All $\beta>0$ & Uniform & $\beta^2e^{-O(1+\beta)}$ \\
    \bottomrule
  \end{tabular}
\end{table}

Our volume-independent lower bound complements recent algorithmic
advances in learning quantum Hamiltonians from thermal states.
Indeed, a uniform lower bound on susceptibility ensures stable
recovery of the interaction coefficients from local expectation
values (Corollary~\ref{cor:inverse-stability}) and improves the
sample complexity of the maximum-entropy Hamiltonian learning
algorithm of Anshu et al.~\cite{AAKS}
(Corollary~\ref{cor:learning}).
Despite these statistical guarantees, maximum-entropy learning
still requires solving a global optimization problem involving
the log-partition function, which can be computationally
challenging.
Recent work has developed polynomial-time learning algorithms
at arbitrary fixed temperatures that bypass the log-partition
function through sum-of-squares relaxations~\cite{BLMT},
local Kubo--Martin--Schwinger (KMS) identifiability
equations~\cite{CAN}, or stationarity tests based on
detailed-balanced Gibbs samplers~\cite{Berg,WYC,Yang26}.
Quantum score matching provides another approach, achieving
optimal sample guarantees at high temperature~\cite{DL}.
These algorithmic guarantees do not, however, directly imply a
volume-independent lower bound on the log-partition Hessian.
Our technique is closely related to recent Hamiltonian learning
strategies based on Gibbs samplers~\cite{Berg,WYC,Yang26}.
A common ingredient is the use of local tests to quantify the
sensitivity of Gibbs states to perturbations of the Hamiltonian.
While these strategies aim to design efficient learning algorithms,
our focus is on a fundamental statistical-mechanical property of
quantum Gibbs states.
To this end, we develop a gradient interpolation framework that
exploits the geometry induced by the GNS inner product to connect
local sensitivity with global thermal fluctuations.

\subsection{Results and proof overview}
We now state our main result.
Consider quantum spin systems on fixed-dimensional lattices with
finite-range interactions of bounded strength and overlap.
A representative example is a finite-range Pauli Hamiltonian with
uniformly bounded coefficients.
The general setting and precise assumptions are specified in
Section~\ref{sec:model}.
Our main result establishes that every interaction-coefficient direction
produces a static linear response bounded away
from zero independently of the number of sites.

\begin{theorem}[Volume-independent strong convexity]\label{thm:main}
  In the local Hamiltonian model of Section~\ref{sec:model}, for every
  inverse temperature $\beta>0$ and every coefficient vector $\mu$
  satisfying~\eqref{eq:interaction-strength}, we have
  \begin{equation}\label{eq:volume-uniform-convexity}
    \nabla_\mu^2\log Z_\beta(\mu)
    \succeq\beta^2e^{-O(1+\beta)}I_m.
  \end{equation}
  The implicit constant depends only on the local parameters and the
  Gram matrix lower bound $c_0$ in~\eqref{eq:interaction-normalization}.
\end{theorem}

By~\eqref{eq:intro-susceptibility}, the Hessian
bound~\eqref{eq:volume-uniform-convexity} is equivalent to the following
bound on the static susceptibility matrix $\chi(\mu)$
\begin{equation}\label{eq:susceptibility-lower-bound}
  \chi(\mu)
  =\frac{1}{\beta}\nabla_\mu^2\log Z_\beta(\mu)
  \succeq\beta e^{-O(1+\beta)}I_m.
\end{equation}
In particular, the smallest eigenvalue of $\chi(\mu)$ stays strictly
positive and bounded below uniformly in the lattice volume.
Because the proof does not assume clustering of Gibbs correlations, the
bounds~\eqref{eq:volume-uniform-convexity}
and~\eqref{eq:susceptibility-lower-bound} remain valid in regimes with
long-range thermal correlations, including finite-volume systems at or
near critical temperatures of the thermodynamic limit whenever the
uniform locality assumptions of Section~\ref{sec:model} hold.

The qualitative temperature scaling in~\eqref{eq:volume-uniform-convexity}
is already illustrated by a single spin.
For one qubit with Hamiltonian $H(\mu)=\mu Z$, where $Z$ is the Pauli
matrix with eigenvalues $+1$ and $-1$, the partition function is
$Z_\beta(\mu)=2\cosh(\beta\mu)$, its log-partition second derivative is
$\beta^2\operatorname{sech}^2(\beta\mu)$, and its static susceptibility
is $\chi(\mu)=\beta\operatorname{sech}^2(\beta\mu)$.
At high temperature ($\beta\to0$), the second derivative scales as
$\beta^2$ (matching the Curie-law scaling $\chi(\mu)\sim\beta$ and the
$\beta^2$ prefactor in Theorem~\ref{thm:main}).
At low temperature ($\beta\to\infty$) with $\mu=1$, the second
derivative is asymptotic to $4\beta^2e^{-2\beta}$.
Thus exponential decay in $\beta$ is qualitatively unavoidable in any
uniform lower bound over bounded local couplings, even for a single spin.

To prove Theorem~\ref{thm:main}, we develop a quantum gradient
interpolation framework, which is our main methodological contribution.
It is inspired by classical inequalities relating a function to its
derivatives~\cite[Lecture~II, p.~125]{Nirenberg59}.
A single Laplacian combines local tests across the whole system,
separating the collective variance estimate into two independent parts.
The first is a coercivity lower bound measuring how strongly the
gradients detect the interaction coefficients while preserving the full
sum of squared coefficients $\norm{v}_2^2$.
We use the word coercivity in its functional-analytic sense, for a
quadratic form bounded below by a multiple of a squared norm.
The second is a norm upper bound on the Laplacian images.
Because the Laplacian acts quasi-locally on each interaction term,
we use the GNS analogue of integration by parts to control the overlap
between these images through spatial decay.
Summing this decay controls all coefficient directions at once,
decoupling local sensitivity from spatial summability without
introducing a volume factor or assuming correlation decay.
Section~\ref{sec:gradient-interpolation} explains this framework in more
detail.

In the noncommutative operator setting, commutators provide a notion of
gradient, as in the differential calculus for GNS-detailed-balanced
semigroups~\cite{CM17,CM20}.
For generic noncommuting lattice Hamiltonians, however, GNS-symmetric
Lindbladians generating completely positive semigroups require
Bohr-frequency eigenoperators that need not be quasi-local, whereas
quasi-local quantum Gibbs samplers relax GNS symmetry to KMS detailed
balance~\cite{CKBG,CKG,DLL}.
The key observation is that our interpolation inequality requires exact
GNS self-adjointness and annihilation of the identity but does not
require complete positivity.
This flexibility allows us to construct quasi-local gradients whose GNS
adjoints are also quasi-local.
Specifically, at each lattice site, we choose an orthonormal basis of
Hermitian operators and apply the Glauber filter to each basis element,
following a filtering technique used by Kuwahara and Saito~\cite{KS22}.
The filtered operators are quasi-local, and the modular self-duality of
the filter ensures that the modular conjugates entering the GNS adjoints
are also quasi-local.
The resulting Laplacian is GNS self-adjoint term by term.
Together with quasi-locality, this allows us to use integration by parts
to establish spatial decay of the Gram matrix, and thus bound the norm of
Laplacian images.

The complementary coercivity bound asks how strongly local tests respond
to perturbations of the interaction coefficients.
This question appears in the local-faithfulness and commutator estimates
of Chen, Anshu, and Nguyen~\cite[Lemmas~III.6--III.7]{CAN}, and also
underlies the stationarity-test analyses of Bergamaschi~\cite{Berg},
Wang, Ye, and Chen~\cite{WYC}, and Yang~\cite{Yang26}.
Our proof of coercivity builds on the local KMS norm comparison
of Chen, Anshu, and Nguyen~\cite[Lemma~III.6]{CAN} in three steps.
First, we improve the temperature dependence of this comparison from
$e^{O(\beta\log\beta)}$ to $e^{O(\beta)}$ by choosing a
temperature-independent frequency cutoff (see also~\cite[Section~3.2]{Yang26}
for related fixed-bandwidth estimates).
Next, we exploit a simple \emph{recovery identity} of the filter, which
states that the Hermitian part of each filtered operator is precisely the
original basis operator.
This identity recovers the original commutator as the anti-Hermitian part
of the filtered one.
Finally, by pairing the two commutators in the KMS inner product, we
transfer the lower bound from the KMS norm of the original commutator to
the GNS norm of the filtered one.
By summing these bounds over all sites and basis operators, we obtain the
desired coercivity bound proportional to $\norm{v}_2^2$.
Combined with the norm bound on the Laplacian images, this coercivity
bound yields the volume-independent lower bounds on variance and thus
static susceptibility.

In Section~\ref{sec:applications}, we discuss concrete implications of our
results for quantum information geometry and Hamiltonian learning.
We first establish a volume-independent lower
bound on the quantum relative entropy $D(\rho_\mu\|\rho_\nu)$ and
show that the inverse Gibbs expectation map $e(\mu)\mapsto\mu$ is
globally Lipschitz with a volume-independent constant.
Second, combining our variance lower bound with the Falk--Bruch inequality
yields a volume-independent lower bound on the symmetric logarithmic
derivative (SLD) quantum Fisher information matrix, and hence on every
Petz monotone quantum Fisher information metric on the Gibbs manifold.
For maximum-entropy Hamiltonian learning of qubit Pauli models,
substituting Theorem~\ref{thm:main} into the stability analysis
of~\cite{AAKS} removes the $m^2$ overhead caused by the $1/m$ curvature
modulus.
At fixed temperature and confidence, the resulting $O(m/\epsilon^2)$
copy bound for $\ell_2$ error $\epsilon$ matches the worst-case scaling
of Haah, Kothari, and Tang~\cite[Theorem~5.5]{HKT} in $m$ and $\epsilon$.
Finally, in the optimization setting of~\cite{GJW}, our strong convexity
bound improves the guaranteed local contraction gap of quantum iterative
scaling and gradient descent from order $m^{-2}$ to order $m^{-1}$.

\paragraph*{Organization.}
Section~\ref{sec:prelim} specifies the Hamiltonian model and introduces
notation used throughout the paper.
It then presents existing tools including the operator Fourier transform,
Lieb--Robinson bounds for spatial truncation, the Falk--Bruch inequality,
and the Schur test.
Section~\ref{sec:gradient-interpolation} concludes the preliminaries
with an outline of the gradient interpolation argument.
Section~\ref{sec:gradients} constructs the filtered gradients and their
associated Laplacian.
Section~\ref{sec:gram} proves the main result, Theorem~\ref{thm:main}.
Section~\ref{sec:applications} explores implications for quantum
information, Hamiltonian learning, and optimization.
Section~\ref{sec:scope} discusses the scope of the results and possible
extensions.

\section{Preliminaries}\label{sec:prelim}
\subsection{Local Hamiltonian model}\label{sec:model}

Let $\Lambda\subset\mathbb Z^D$ be a finite nonempty set of lattice sites,
each carrying a $d$-dimensional Hilbert space $\mathbb C^d$.
The full system contains $n=|\Lambda|$ spins.

Distances are measured in the lattice metric
$\operatorname{dist}(x,y)=\sum_{j=1}^D|x_j-y_j|$, with
$\operatorname{dist}(X,Y)=\min_{x\in X,y\in Y}\operatorname{dist}(x,y)$
for nonempty sets and
$\operatorname{dist}(i,X)=\operatorname{dist}(\{i\},X)$.
For nonempty $X\subset\Lambda$, let
$B(X,r)=\{x\in\Lambda:\operatorname{dist}(x,X)\le r\}$ denote the
closed radius-$r$ neighborhood of $X$, and write $B(i,r)$ for the
ball centered at site $i$.

We consider Hamiltonians of the form
\begin{equation*}
  H(\mu)=\sum_{a=1}^m \mu_a E_a,
\end{equation*}
where $\mu\in\mathbb R^m$ and the interaction observables $E_a$ are
Hermitian, traceless, and satisfy $\norm{E_a}\le1$.
We require the interaction terms to be traceless because adding a
scalar multiple of the identity to the Hamiltonian does not change
the Gibbs state.
For inverse temperature $\beta>0$, the partition function and the
Gibbs state are given by
\begin{equation}\label{eq:gibbs-state}
  Z_\beta(\mu)=\operatorname{Tr}e^{-\beta H(\mu)},
  \qquad
  \rho_\mu=\frac{e^{-\beta H(\mu)}}{Z_\beta(\mu)}.
\end{equation}
When the dependence on $\mu$ is clear, we write $H$ and $\rho$ for
$H(\mu)$ and $\rho_\mu$, respectively.

The Gibbs state $\rho$ is diagonal in the energy eigenbasis of $H$.
We fix an orthonormal eigenbasis $\{|j\rangle\}$ of $H$ and write
\begin{equation*}
  H|j\rangle=\varepsilon_j|j\rangle,
  \qquad
  \rho|j\rangle=p_j|j\rangle,
  \qquad
  p_j=\frac{e^{-\beta\varepsilon_j}}{Z_\beta}.
\end{equation*}
We use $j,k$ to index many-body eigenstates and $i$ to index
lattice sites.

\paragraph*{Locality and interaction strength.}
Each interaction term $E_a$ acts on a nonempty set $S_a$ of at most
$\kappa$ sites. We assume that the interactions have finite range,
so that $\operatorname{diam}(S_a)\le r_0$, and bounded overlap,
so that each site is acted on by at most $q$ interaction terms.
We further impose a uniform bound on the interaction strength per site,
\begin{equation}\label{eq:interaction-strength}
  \sup_{i\in\Lambda}\sum_{a:i\in S_a}|\mu_a|\le g.
\end{equation}
Since $\norm{E_a}\le1$, this also bounds the sum of the norms of
the interaction terms acting on any given site by $g$.

\paragraph*{Nondegeneracy of the interaction coordinates.}
We require that the interaction terms remain uniformly linearly
independent as the system size grows.
Specifically, we assume that the normalized Hilbert--Schmidt Gram
matrix with entries
\begin{equation*}
  G_{ab}=d^{-n}\operatorname{Tr}(E_a E_b)
\end{equation*}
satisfies $G\succeq c_0 I_m$ for some
$c_0\in\linterval{0}{1}$ independent of the volume.
Equivalently, writing $W=\sum_a v_a E_a$, we require
\begin{equation}\label{eq:interaction-normalization}
  d^{-n}\operatorname{Tr}(W^2)\ge c_0\norm{v}_2^2
  \qquad\text{for every }v\in\mathbb R^m.
\end{equation}
Since the interaction terms are traceless, $G$ is precisely their
covariance matrix in the maximally mixed state.
Our main result extends this nondegeneracy at infinite temperature
to the BKM covariance at every positive temperature.

Distinct nonidentity Pauli strings satisfy this condition with $c_0=1$.
More generally, in any local dimension $d\ge2$, it suffices that
the terms are pairwise orthogonal and
$d^{-n}\operatorname{Tr}(E_a^2)\ge c_0$ for every $a$.
Orthogonality is sufficient but not necessary.

\paragraph*{Convention.}
We fix positive integers $D,\kappa,q$ and an integer $d\ge2$.
We may enlarge the range and strength bounds so that $r_0,g\ge1$.
All estimates are uniform in the finite region $\Lambda$.
Throughout the paper, constants implicit in asymptotic notation may
depend on the local parameters $D,d,\kappa,q,r_0,g,c_0$, but are
independent of the system size and inverse temperature, unless
otherwise specified.

\subsection{Inner products and norms}\label{sec:weighted-forms}
For coefficient vectors, $\norm{v}_2$ denotes the Euclidean norm.
For operators, $\norm{A}$ denotes the operator norm and
$\norm{A}_F={(\operatorname{Tr}A^\dagger A)}^{1/2}$ the Frobenius norm,
associated with the inner product
$\langle A,B\rangle_{\HS}=\operatorname{Tr}(A^\dagger B)$.
For an $m\times m$ matrix $K$, we use the spectral norm
$\norm{K}=\sup_{\norm{v}_2=1}\norm{Kv}_2$.
For a linear map $\mathcal T$ on operators, we use the induced norm
$\norm{\mathcal T}_{\infty\to\infty}=\sup_{\norm{A}=1}\norm{\mathcal T(A)}$.
For an operator $A=A_S\otimes I_{S^c}$ supported on $S$, we often
identify $A$ with its restriction $A_S$. In particular,
\begin{equation*}
  d^{-n}\operatorname{Tr}(A^\dagger A)
  =d^{-|S|}\operatorname{Tr}_S(A_S^\dagger A_S).
\end{equation*}

Let $\rho$ be a Gibbs state.
For arbitrary operators $A,B$, the GNS inner product is
$\langle A,B\rangle_G=\operatorname{Tr}(\rho A^\dagger B)$, and the
symmetric KMS inner product is
$\langle A,B\rangle_K=\operatorname{Tr}(\sqrt\rho A^\dagger\sqrt\rho B)$.
Their squared norms are $\norm{A}_G^2=\langle A,A\rangle_G$ and
$\norm{A}_K^2=\langle A,A\rangle_K$.
For a Hermitian observable $W$, let
$W_0=W-\operatorname{Tr}(\rho W)I$ denote its centered version.
Then we can express its thermal variance as
\begin{equation*}
  \operatorname{Var}_\rho(W)
  =\operatorname{Tr}(\rho W^2)-{(\operatorname{Tr}(\rho W))}^2
  =\norm{W_0}_G^2.
\end{equation*}

The BKM form is defined as
\begin{equation*}
  \mathsf B_\rho(A,B)
  =\int_0^1\operatorname{Tr}(\rho^t A^\dagger\rho^{1-t}B)\,dt,
\end{equation*}
and we abbreviate its quadratic form as
$\mathsf B_\rho(A)=\mathsf B_\rho(A,A)$.

All three inner products arise from the one-parameter family
$\operatorname{Tr}(\rho^t A^\dagger\rho^{1-t}B)$, with GNS at $t=1$,
KMS at the symmetric midpoint $t=1/2$, and BKM as the uniform average over
$t\in[0,1]$.
We first record some elementary comparisons between these forms.
\begin{lemma}[Comparison of weighted norms]\label{lem:weighted-norms}
  For every Hermitian or anti-Hermitian operator $A$,
  \begin{equation}\label{eq:weighted-norm-order}
    \norm{A}_K^2\le\mathsf B_\rho(A)\le\norm{A}_G^2.
  \end{equation}
  Moreover, for every operator $A$ (not necessarily Hermitian),
  $\norm{A}_K\le\norm{A}$ and $\norm{A}_G\le\norm{A}$.
\end{lemma}
\begin{proof}
  In the energy eigenbasis, write $A_{jk}=\langle j|A|k\rangle$.
  Inserting the identity between $A^\dagger$ and $\rho^{1-t}$ gives
  \begin{equation*}
    \operatorname{Tr}(\rho^t A^\dagger\rho^{1-t}A)
    =\sum_{j,k}p_k^t p_j^{1-t}|A_{jk}|^2.
  \end{equation*}
  Taking $t=1$, taking $t=1/2$, and integrating over $t\in[0,1]$,
  respectively, we obtain
  \begin{equation*}
    \begin{aligned}
      \norm{A}_G^2 &=\sum_{j,k}p_k|A_{jk}|^2,\\
      \norm{A}_K^2 &=\sum_{j,k}\sqrt{p_j p_k}\,|A_{jk}|^2,\\
      \mathsf B_\rho(A) &=\sum_{j,k}M_{\log}(p_j,p_k)|A_{jk}|^2,
    \end{aligned}
  \end{equation*}
  where the logarithmic mean is
  \begin{equation}\label{eq:logarithmic-mean}
    M_{\log}(p,q)=\int_0^1 p^{1-t}q^t\,dt
    =\begin{cases}
      (p-q)/(\log p-\log q), & p\ne q,\\
      p, & p=q.
    \end{cases}
  \end{equation}
  Suppose now that $A$ is Hermitian or anti-Hermitian, so that
  $A^\dagger=\pm A$.
  Then $A_{kj}=\pm\overline{A_{jk}}$, so $|A_{kj}|^2=|A_{jk}|^2$.
  Interchanging $j$ and $k$ in the GNS sum therefore gives
  \begin{equation*}
    \norm{A}_G^2=\sum_{j,k}p_k|A_{jk}|^2
    =\sum_{j,k}p_j|A_{kj}|^2
    =\sum_{j,k}p_j|A_{jk}|^2.
  \end{equation*}
  Averaging the first and last sums yields
  \begin{equation}\label{eq:gns-symmetrized}
    \norm{A}_G^2=\sum_{j,k}\frac{p_j+p_k}{2}|A_{jk}|^2.
  \end{equation}
  The scalar inequalities
  $\sqrt{p_j p_k}\le M_{\log}(p_j,p_k)\le(p_j+p_k)/2$
  now give~\eqref{eq:weighted-norm-order} term by term.

  For arbitrary $A$, the comparison with $\norm{A}$ follows from
  H\"older's inequality for Schatten norms,
  \begin{equation*}
    \begin{aligned}
      \norm{A}_K^2
      &=\operatorname{Tr}(\sqrt\rho A^\dagger\sqrt\rho A)
      \le\norm{\sqrt\rho}_F^2\norm{A}^2=\norm{A}^2,\\
      \norm{A}_G^2
      &=\operatorname{Tr}(\rho A^\dagger A)
      \le\operatorname{Tr}(\rho)\norm{A^\dagger A}=\norm{A}^2.
    \end{aligned}
  \end{equation*}
\end{proof}

\subsection{Operator Fourier transform}\label{sec:fourier}
We introduce the operator Fourier transform,
which is used in Section~\ref{sec:gradients} to construct quasi-local
operators from single-site observables.

Let $\operatorname{ad}_H$ denote the commutator superoperator
defined by $\operatorname{ad}_H(A)=[H,A]$. In the energy eigenbasis of $H$,
\begin{equation*}
  {[\,\operatorname{ad}_H(A)\,]}_{jk}
  =(\varepsilon_j-\varepsilon_k)A_{jk}.
\end{equation*}
Thus each matrix element $A_{jk}$ corresponds to a Bohr frequency
$\varepsilon_j-\varepsilon_k$. A scalar filter $h\colon\mathbb R\to\mathbb C$
assigns a weight to each such frequency, defining the spectral multiplier
\begin{equation}\label{eq:multiplier-definition}
  {[h(\operatorname{ad}_H)A]}_{jk}=h(\varepsilon_j-\varepsilon_k)A_{jk}.
\end{equation}

For $h\in L^1(\mathbb R)$, we define the Fourier transform by
\begin{equation*}
  \widehat h(t)=\frac{1}{2\pi}\int_{\mathbb R}h(x)e^{-itx}\,dx.
\end{equation*}
By the Plancherel theorem, this transform extends from
$L^1(\mathbb R)\cap L^2(\mathbb R)$ to $L^2(\mathbb R)$.
With this normalization, the Plancherel identity reads
\begin{equation*}
  \norm{\widehat h}_{L^2}^2=\frac{1}{2\pi}\norm{h}_{L^2}^2
  \qquad\text{for every } h\in L^2(\mathbb R).
\end{equation*}

The first-order Sobolev space on $\mathbb R$ is
\begin{equation*}
  H^1(\mathbb R)
  =\{h\in L^2(\mathbb R): h'\in L^2(\mathbb R)\},
\end{equation*}
where $h'$ denotes the weak derivative of $h$.
We equip this space with the norm
\begin{equation*}
  \norm{h}_{H^1}
  =\bigl(\norm{h}_{L^2}^2+\norm{h'}_{L^2}^2\bigr)^{1/2}.
\end{equation*}
Each $h\in H^1(\mathbb R)$ has a unique continuous representative.
We use this representative to evaluate $h$ at the Bohr frequencies
in~\eqref{eq:multiplier-definition}.

The following lemma expresses spectral filtering in terms of real-time
evolution and bounds the norm of the filtered operator. It also shows
that $h\in H^1(\mathbb R)$ suffices for $\widehat h$ to be integrable.
\begin{lemma}[Fourier representation and multiplier bounds]%
  \label{lem:operator-fourier}
  Suppose that $h\colon\mathbb R\to\mathbb C$ admits the Fourier
  representation
  \begin{equation*}
    h(x)=\int_{\mathbb R}\widehat h(t)e^{itx}\,dt,
    \qquad \widehat h\in L^1(\mathbb R).
  \end{equation*}
  Then, for every operator $A$,
  \begin{equation}\label{eq:filter-fourier}
    h(\operatorname{ad}_H)A
    =\int_{\mathbb R}\widehat h(t)e^{itH}Ae^{-itH}\,dt,
  \end{equation}
  and consequently
  \begin{equation*}
    \norm{h(\operatorname{ad}_H)A}
    \le\norm{\widehat h}_{L^1}\norm{A}.
  \end{equation*}
  In particular, every $h\in H^1(\mathbb R)$ admits such a
  representation and satisfies
  \begin{equation}\label{eq:fourier-l1-bound}
    \norm{\widehat h}_{L^1}
    \le\frac{1}{\sqrt2}\norm{h}_{H^1}.
  \end{equation}
\end{lemma}
\begin{proof}
  Since $\norm{e^{itH}Ae^{-itH}}=\norm{A}$ and $\widehat h\in L^1(\mathbb R)$,
  the integral in~\eqref{eq:filter-fourier} converges in operator norm.
  In the energy eigenbasis, its $(j,k)$ entry is
  \begin{equation*}
    \int_{\mathbb R}\widehat h(t)e^{it(\varepsilon_j-\varepsilon_k)}
      A_{jk}\,dt
    =h(\varepsilon_j-\varepsilon_k)A_{jk}.
  \end{equation*}
  Combined with~\eqref{eq:multiplier-definition}, this
  shows~\eqref{eq:filter-fourier}.
  The triangle inequality then gives
  \begin{equation*}
    \norm{h(\operatorname{ad}_H)A}
    \le\int_{\mathbb R}|\widehat h(t)|\,\norm{e^{itH}Ae^{-itH}}\,dt
    =\norm{\widehat h}_{L^1}\norm{A}.
  \end{equation*}

  Now let $h\in H^1(\mathbb R)$. Since $\widehat{h'}(t)=it\widehat h(t)$
  almost everywhere, the Plancherel identity gives
  \begin{equation*}
    \begin{aligned}
      \int_{\mathbb R}(1+t^2)|\widehat h(t)|^2\,dt
      &=\int_{\mathbb R}\bigl(
        |\widehat h(t)|^2+|\widehat{h'}(t)|^2\bigr)\,dt\\
      &=\frac{\norm{h}_{L^2}^2+\norm{h'}_{L^2}^2}{2\pi}
      =\frac{\norm{h}_{H^1}^2}{2\pi}.
    \end{aligned}
  \end{equation*}
  By Cauchy--Schwarz,
  \begin{equation*}
    \norm{\widehat h}_{L^1}^2
    \le\left(\int_{\mathbb R}\frac{dt}{1+t^2}\right)
      \left(\int_{\mathbb R}(1+t^2)|\widehat h(t)|^2\,dt\right)
    =\frac12\norm{h}_{H^1}^2,
  \end{equation*}
  proving~\eqref{eq:fourier-l1-bound}.
  Since $\widehat h\in L^1(\mathbb R)$, its inverse Fourier integral
  defines a continuous function that agrees with $h$ almost everywhere
  by $L^2$ inversion. It is therefore the continuous representative of $h$,
  so the Fourier representation holds at every $x\in\mathbb R$.
\end{proof}

Some of the filters used below do not have integrable Fourier transforms.
Their Fourier representations involve the Dirac delta $\delta_0$
and singular integrals understood in the Cauchy principal value sense.
For an odd kernel $k(t)=O(1/t)$ near the origin that is integrable
away from the origin, we write
\begin{equation}\label{eq:principal-value}
  \begin{aligned}
    \operatorname{pv}\int_{\mathbb R} k(t)f(t)\,dt
    &:=\lim_{\epsilon\downarrow0}
      \int_{|t|\ge\epsilon}k(t)f(t)\,dt\\
    &=\int_0^\infty k(t)\bigl(f(t)-f(-t)\bigr)\,dt
  \end{aligned}
\end{equation}
for any bounded function $f$ that is continuously differentiable
near the origin.
The difference $f(t)-f(-t)=O(t)$ cancels the singularity of $k$
at $t=0$.

\subsection{Lieb--Robinson bounds and spatial truncation}%
\label{sec:spatial-truncation}

The Fourier representation in Section~\ref{sec:fourier} relates
spectral filtering to real-time evolution.
To establish the quasi-locality of filtered observables, we first
need to control how far an initially local observable spreads under
this evolution.

The Lieb--Robinson bound~\cite{LR72,NOS06} quantifies this spreading
through the decay of commutators with distant observables.
It also allows us to approximate a time-evolved observable by an
operator supported on a prescribed region.

For a region $R\subseteq\Lambda$, we define the spatial truncation
of an operator $A$ to $R$ by
\begin{equation*}
  T_R(A)=d^{-|R^c|}\operatorname{Tr}_{R^c}(A)\otimes I_{R^c},
\end{equation*}
with tensor factors in their original order.
This map is contractive in the operator norm and leaves every
operator supported on $R$ unchanged.
For truncation to a ball $B(i,r)$, we write $T_{i,r}=T_{B(i,r)}$.

To bound the truncation error uniformly in the lattice volume, we use the
lattice sum
\begin{equation*}
  S(t)=\sum_{z\in\mathbb Z^D}e^{-t|z|_1}
  =\left(\frac{1+e^{-t}}{1-e^{-t}}\right)^D,
  \qquad t>0.
\end{equation*}
We will frequently use the following estimate for any fixed $b>0$
and any positive length $\ell_\beta=O(1+\beta)$.
Since $e^t-1\ge t$ for $t>0$, we have
\begin{equation}\label{eq:lattice-sum-bound}
  S\left(\frac{1}{b\ell_\beta}\right)
  =\left(1+\frac{2}{e^{1/(b\ell_\beta)}-1}\right)^D
  \le (1+2b\ell_\beta)^D
  =O((1+\beta)^D).
\end{equation}

\begin{theorem}[Finite-range Lieb--Robinson bound]\label{thm:lr}
  Let $H$ be a Hamiltonian satisfying the assumptions of
  Section~\ref{sec:model}, and set $\upsilon=2\kappa ge^{r_0}$.
  For any operators $A_X$ and $B_Y$ supported on $X$ and $Y$,
  respectively, and every $t\in\mathbb R$,
  \begin{equation}\label{eq:lieb-robinson-bound}
    \norm{[e^{itH}A_X e^{-itH},B_Y]}
    \le 2\norm{A_X}\norm{B_Y}
    \sum_{x\in X,y\in Y}e^{-\operatorname{dist}(x,y)+\upsilon|t|}.
  \end{equation}
  Moreover, if $X\subseteq B(i,r_0)$ and $|X|\le s$, then
  for every $r\ge0$,
  \begin{equation}\label{eq:real-time-locality}
    \norm{e^{itH}A_X e^{-itH}-T_{i,r}(e^{itH}A_X e^{-itH})}
    \le 2\norm{A_X}s e^{r_0/2}S(1/2)e^{\upsilon|t|-r/2}.
  \end{equation}
\end{theorem}
\begin{proof}
  We first establish~\eqref{eq:lieb-robinson-bound} with the
  explicit velocity $\upsilon=2\kappa ge^{r_0}$.
  Define the interaction matrix $J$ by
  \begin{equation*}
    J_{xy}=\sum_{a:x,y\in S_a}|\mu_a|\norm{E_a}.
  \end{equation*}
  Using the interaction-chain expansion from the proof
  of~\cite[Theorem~2.1]{NOS06}, we bound the commutator by
  \begin{equation*}
    \norm{[e^{itH}A_X e^{-itH},B_Y]}
    \le 2\norm{A_X}\norm{B_Y}
    \sum_{x\in X,y\in Y}{(e^{2|t|J})}_{xy}.
  \end{equation*}
  Set $a_0=\kappa ge^{r_0}$.
  For each support $S_a$ containing $x$, the sum over $y\in S_a$
  has at most $\kappa$ terms, each bounded by $e^{r_0}$ because
  $\operatorname{diam}(S_a)\le r_0$.
  Using $\norm{E_a}\le1$ and~\eqref{eq:interaction-strength}, we obtain
  \begin{equation*}
    \sum_y J_{xy}e^{\operatorname{dist}(x,y)}
    =\sum_{a:x\in S_a}|\mu_a|\norm{E_a}
      \sum_{y\in S_a}e^{\operatorname{dist}(x,y)}
    \le\kappa e^{r_0}\sum_{a:x\in S_a}|\mu_a|
    \le a_0.
  \end{equation*}
  We now prove by induction that
  $(J^k)_{xy}\le a_0^k e^{-\operatorname{dist}(x,y)}$ for all $k\ge0$.
  The case $k=0$ follows from $J^0=I$.
  Using the induction hypothesis, the triangle inequality for the lattice
  distance, and the weighted row bound above, we obtain
  \begin{equation*}
    \begin{aligned}
      (J^{k+1})_{xy}
      &=\sum_z J_{xz}(J^k)_{zy}
      \le a_0^k\sum_z J_{xz}e^{-\operatorname{dist}(z,y)}\\
      &\le a_0^k e^{-\operatorname{dist}(x,y)}
        \sum_z J_{xz}e^{\operatorname{dist}(x,z)}
      \le a_0^{k+1}e^{-\operatorname{dist}(x,y)}.
    \end{aligned}
  \end{equation*}
  Summing the exponential series, we obtain
  ${(e^{2|t|J})}_{xy}\le e^{-\operatorname{dist}(x,y)}e^{2a_0|t|}$.
  Since $2a_0=\upsilon$, this proves~\eqref{eq:lieb-robinson-bound}.

  To prove~\eqref{eq:real-time-locality}, we first express $T_{i,r}$
  as a composition of single-site averages.
  At each site $y\notin B(i,r)$, we average $U_y A U_y^\dagger$
  over unitaries $U_y$ acting on $y$ with respect to normalized Haar
  measure. Each such map is a contraction in the operator norm.
  We telescope the differences between successive averages to obtain
  \begin{equation*}
    \norm{A-T_{i,r}A}
    \le\sum_{y\notin B(i,r)}\sup_{U_y\text{ unitary}}\norm{[A,U_y]}.
  \end{equation*}
  See~\cite[Lemma~4.1]{NSY19} for details.
  We apply this estimate to $A=e^{itH} A_X e^{-itH}$.
  For $x\in X\subset B(i,r_0)$ and $y\notin B(i,r)$,
  $\operatorname{dist}(x,y)>r-r_0$.
  We use this distance bound on one of the two factors in
  $e^{-\operatorname{dist}(x,y)}=(e^{-\operatorname{dist}(x,y)/2})^2$
  to obtain
  \begin{equation*}
    \sum_{y\notin B(i,r)}e^{-\operatorname{dist}(x,y)}
    \le e^{-(r-r_0)/2}\sum_{y\in\Lambda}e^{-\operatorname{dist}(x,y)/2}
    \le e^{-(r-r_0)/2}S(1/2).
  \end{equation*}
  We conclude~\eqref{eq:real-time-locality} by
  substituting~\eqref{eq:lieb-robinson-bound} into the telescoping estimate and
  summing over the at most $s$ sites in $X$.
\end{proof}

The filtered operators of Section~\ref{sec:gradients} are time averages
of Heisenberg-evolved local operators against a kernel that decays in
time.
To bound the spatial truncation error, we estimate the short- and
long-time contributions separately.
For short times, the Lieb--Robinson bound localizes the evolved operator
on a ball.
For long times, the decay of the kernel suppresses the contribution.
Splitting the time integral at a time proportional to the radius
balances the two effects.
We record the method in the following form.
\begin{lemma}[Spatial truncation error]%
  \label{lem:time-splitting}
  Let $i\in\Lambda$ and $r\ge0$, let $\upsilon$ be the velocity in
  Theorem~\ref{thm:lr}, let ${\{X(t)\}}_{t\in\mathbb R}$ be a bounded
  measurable family of operators, and let $\eta\ge0$ be integrable on
  $\mathbb R$.
  Suppose that, for some $a_1,a_2\ge0$ and every $t\in\mathbb R$,
  \begin{equation}\label{eq:time-splitting-hypothesis}
    \norm{(I-T_{i,r})X(t)}\le\min\{a_1e^{\upsilon|t|-r/2},a_2\}.
  \end{equation}
  Then
  \begin{equation}\label{eq:time-splitting}
    \norm[\Big]{(I-T_{i,r})\int_{\mathbb R}\eta(t)X(t)\,dt}
    \le a_1e^{-r/4}\int_{|t|\le r/(4\upsilon)}\eta(t)\,dt
      +a_2\int_{|t|>r/(4\upsilon)}\eta(t)\,dt.
  \end{equation}
\end{lemma}
\begin{proof}
  The map $T_{i,r}$ is linear and bounded, so $I-T_{i,r}$ commutes with
  the integral.
  The triangle inequality bounds the left-hand side
  of~\eqref{eq:time-splitting} by
  $\int_{\mathbb R}\eta(t)\norm{(I-T_{i,r})X(t)}\,dt$.
  For $|t|\le r/(4\upsilon)$, we have $\upsilon|t|-r/2\le-r/4$, so we use
  the first branch of~\eqref{eq:time-splitting-hypothesis}.
  For $|t|>r/(4\upsilon)$, we use the second branch.
\end{proof}
For $X(t)=e^{itH}A_X e^{-itH}$ with $A_X$ as
in~\eqref{eq:real-time-locality}, the
hypothesis~\eqref{eq:time-splitting-hypothesis} holds with
$a_1=2\norm{A_X}se^{r_0/2}S(1/2)$ and $a_2=2\norm{A_X}$, because
$T_{i,r}$ is a contraction.
The resulting localization length is set by $\upsilon$ and by the decay
rate of $\eta$.

\subsection{The Falk--Bruch inequality and the Schur test}%
\label{sec:falk-bruch}

For a perturbation $W=\sum_a v_a E_a$, the curvature of $\log Z_\beta$
in the direction $v$ is $\beta^2\mathsf B_\rho(W_0)$
by~\eqref{eq:hessian-bkm-identity}.
We use gradient interpolation (Section~\ref{sec:gradient-interpolation})
to bound the ordinary thermal variance $\operatorname{Var}_\rho(W)$ from below.
To transfer this bound to the curvature, we need a lower bound on
$\mathsf B_\rho(W_0)$ in terms of the variance.
When $W$ commutes with $H$, the BKM covariance and the variance coincide.
In general, the comparison in Lemma~\ref{lem:weighted-norms} goes in the
opposite direction, $\mathsf B_\rho(W_0)\le\operatorname{Var}_\rho(W)$.
We therefore use the Falk--Bruch inequality~\cite{FB69,DLS78} to obtain
a bound in the other direction.

\begin{lemma}[Falk--Bruch inequality]\label{lem:falk-bruch}
  For every Hermitian observable $W$,
  $\operatorname{Tr}\rho[W,[\beta H,W]]\ge0$ and
  \begin{equation}\label{eq:falk-bruch-comparison}
    {\operatorname{Var}_\rho(W)}^2\le\mathsf B_\rho(W_0)
    \left(\operatorname{Var}_\rho(W)
      +\frac14\operatorname{Tr}\rho[W,[\beta H,W]]\right).
  \end{equation}
\end{lemma}
\begin{proof}
  Applying~\eqref{eq:gns-symmetrized} to the centered observable $W_0$,
  we obtain
  \begin{equation*}
    \operatorname{Var}_\rho(W)=\norm{W_0}_G^2
    =\sum_{j,k}\frac{p_j+p_k}{2}|(W_0)_{jk}|^2,
  \end{equation*}
  where $(W_0)_{jk}=\langle j|W_0|k\rangle$ are the matrix entries of
  $W_0$ in the energy eigenbasis of $H$.
  In the same eigenbasis, the BKM covariance is
  \begin{equation*}
    \mathsf B_\rho(W_0)
    =\sum_{j,k}M_{\log}(p_j,p_k)|(W_0)_{jk}|^2,
  \end{equation*}
  where $M_{\log}$ is defined in~\eqref{eq:logarithmic-mean}.
  To bound the variance from above using the Cauchy--Schwarz inequality,
  we multiply and divide each summand by $\sqrt{M_{\log}(p_j,p_k)}$.
  We then obtain
  \begin{equation*}
    \begin{aligned}
      \operatorname{Var}_\rho(W)^2
      &=\left(\sum_{j,k}
        \sqrt{M_{\log}(p_j,p_k)}\,|(W_0)_{jk}|
        \frac{p_j+p_k}{2\sqrt{M_{\log}(p_j,p_k)}}\,|(W_0)_{jk}|
        \right)^2\\
      &\le\mathsf B_\rho(W_0)
        \sum_{j,k}\frac{(p_j+p_k)^2}{4M_{\log}(p_j,p_k)}|(W_0)_{jk}|^2.
    \end{aligned}
  \end{equation*}

  For $p,q>0$, using $pq/M_{\log}(p,q)\le\sqrt{pq}\le(p+q)/2$,
  we obtain
  \begin{equation*}
    \frac{(p+q)^2}{4M_{\log}(p,q)}
    =\frac{pq}{M_{\log}(p,q)}+\frac14(p-q)(\log p-\log q)
    \le\frac{p+q}{2}+\frac14(p-q)(\log p-\log q).
  \end{equation*}
  As a result,
  \begin{equation*}
    \begin{aligned}
      \sum_{j,k}\frac{(p_j+p_k)^2}{4M_{\log}(p_j,p_k)}|(W_0)_{jk}|^2
      &\le\operatorname{Var}_\rho(W)\\
      &\quad+\frac14\sum_{j,k}(p_j-p_k)(\log p_j-\log p_k)|(W_0)_{jk}|^2.
    \end{aligned}
  \end{equation*}

  The two differences in the last sum are the factors arising from
  commutators with $\rho$ and $\beta H$, respectively.
  Indeed, since $\log p_j-\log p_k=\beta(\varepsilon_k-\varepsilon_j)$,
  \begin{equation*}
    \begin{aligned}
      [\rho,W_0]_{jk}&=(p_j-p_k)(W_0)_{jk},\\
      [\beta H,W_0]_{kj}&=(\log p_j-\log p_k)\overline{(W_0)_{jk}}.
    \end{aligned}
  \end{equation*}
  Using cyclicity of the trace and the fact that $W_0$ differs from $W$
  by a scalar multiple of the identity, we find
  \begin{equation*}
    \begin{aligned}
      \sum_{j,k}(p_j-p_k)(\log p_j-\log p_k)|(W_0)_{jk}|^2
      &=\operatorname{Tr}\bigl([\rho,W_0][\beta H,W_0]\bigr)\\
      &=\operatorname{Tr}\rho[W,[\beta H,W]].
    \end{aligned}
  \end{equation*}
  Since the logarithm is increasing, $\operatorname{Tr}\rho[W,[\beta H,W]]\ge0$.
  This completes the proof.
\end{proof}

To prove the double-commutator estimate in Lemma~\ref{lem:variance-bkm}
(and later the Gram-matrix estimate in Proposition~\ref{prop:gram}),
we need to bound the operator norm of a matrix independently of
its dimension.
We use the following Schur test to reduce this task to bounding
its absolute row and column sums.
\begin{lemma}[Schur test~{\cite[Theorem~5.2, p.~22]{HS78}}]\label{lem:schur}
  Let $K=(K_{ac})$ be a finite matrix with absolute row sums at most $R$
  and absolute column sums at most $C$.
  Then
  \begin{equation*}
    \norm{K}\le\sqrt{RC}.
  \end{equation*}
  If $K$ is Hermitian, a uniform absolute row bound $R$ implies
  $|v^\dagger Kv|\le R\norm{v}_2^2$.
\end{lemma}
\begin{proof}
  Applying Cauchy--Schwarz to each row, we obtain
  \begin{equation*}
    |(Kv)_a|^2
    \le \left(\sum_c |K_{ac}|\right)
        \left(\sum_c |K_{ac}||v_c|^2\right)
    \le R\sum_c |K_{ac}||v_c|^2.
  \end{equation*}
  Summing over $a$,
  \begin{equation*}
    \norm{Kv}_2^2
    \le R\sum_c |v_c|^2\sum_a |K_{ac}|
    \le RC\norm{v}_2^2.
  \end{equation*}
  Hence $\norm{K}\le\sqrt{RC}$.
  If $K$ is Hermitian, its absolute column sums coincide with
  the corresponding absolute row sums, so we may take $C=R$.
  Therefore,
  \begin{equation*}
    |v^\dagger Kv|\le\norm{K}\norm{v}_2^2\le R\norm{v}_2^2.
  \end{equation*}
\end{proof}

\subsection{Gradient interpolation}\label{sec:gradient-interpolation}
We conclude the preliminaries with an outline of the strategy that
organizes the proof in Sections~\ref{sec:gradients} and~\ref{sec:gram}.
Recall that our goal is to establish a volume-independent lower
bound on the Hessian of the log-partition function.
Using the Falk--Bruch inequality and the locality of the interactions,
Lemma~\ref{lem:variance-bkm} reduces this problem to establishing a
variance lower bound for $W=\sum_a v_a E_a$,
\begin{equation*}
  \operatorname{Var}_\rho(W)
  =\norm{W_0}_G^2
  \ge e^{-O(1+\beta)}\norm{v}_2^2.
\end{equation*}
Our approach to this variance lower bound is inspired by a
classical interpolation inequality that relates the variance of a
periodic function to those of its first and second derivatives.

\paragraph*{A classical interpolation principle.}
For a nonconstant real periodic function $f\in H^2(\mathbb T)$ on
$\mathbb T=\mathbb R/\mathbb Z$ with normalized Lebesgue measure and
mean $\bar f$, nonconstancy ensures $\norm{f''}_2>0$ and integration by
parts gives $\norm{f'}_2^2=-\langle f-\bar f,f''\rangle$.
Cauchy--Schwarz therefore yields
\begin{equation}\label{eq:classical-interpolation}
  \operatorname{Var}(f)\ge\frac{\norm{f'}_2^4}{\norm{f''}_2^2}.
\end{equation}
This is an elementary instance of derivative
interpolation~\cite{Nirenberg59}.
Its usefulness here is that the first- and second-derivative estimates
can be proved separately.

To carry this argument to quantum observables, replace the function $f$
by a Hermitian observable $W$, and its constant mean by
$\operatorname{Tr}(\rho W)I$.
Thus the centered observable $W_0=W-\operatorname{Tr}(\rho W)I$ plays the
role of $f-\bar f$.
The analogue of a derivative is a family of linear maps $\delta$ that
annihilate $I$, just as differentiation annihilates constant functions.
We seek a positive semidefinite Laplacian
$\mathcal L=\sum\delta^\sharp\delta$, where $\sharp$ denotes the adjoint
for the GNS inner product
$\langle X,Y\rangle_G=\operatorname{Tr}(\rho X^\dagger Y)$ defined in
Section~\ref{sec:weighted-forms}.
This is the counterpart of the positive semidefinite classical Laplacian
$-\partial_x^2$.

Because $\mathcal L$ is GNS self-adjoint and satisfies $\mathcal LI=0$,
we have $\langle I,\mathcal LW\rangle_G=0$ and
$\langle W_0,\mathcal LW\rangle_G=\langle W,\mathcal LW\rangle_G$.
Cauchy--Schwarz now gives, whenever $\mathcal LW\ne0$,
\begin{equation}\label{eq:gradient-variance}
  \operatorname{Var}_\rho(W)
  \ge\frac{|\langle W,\mathcal LW\rangle_G|^2}{\norm{\mathcal LW}_G^2}.
\end{equation}
For $W=\sum_a v_a E_a$, it therefore suffices to prove coercivity,
$\langle W,\mathcal LW\rangle_G\ge e^{-O(1+\beta)}\norm{v}_2^2$,
and a norm bound,
$\norm{\mathcal LW}_G^2\le(1+\beta)^{O(1)}\norm{v}_2^2$.
Together these yield
\begin{equation*}
  \operatorname{Var}_\rho(W)
  \ge e^{-O(1+\beta)}\norm{v}_2^2.
\end{equation*}

\paragraph*{Commutators as gradients.}
To construct a Laplacian with these properties, we first look for local
derivatives that detect changes in every interaction coefficient.
For a Hermitian operator $P$, differentiating the conjugation of an
observable $X$ by $e^{itP}$ at $t=0$ yields
\begin{equation*}
  \left.\frac{d}{dt}\bigl(e^{itP}Xe^{-itP}\bigr)\right|_{t=0}
  =i[P,X].
\end{equation*}
The factor $i$ does not affect the squared norm of the commutator.
Like an ordinary derivative, the map $X\mapsto[P,X]$ annihilates the
identity and obeys the product rule $[P,XY]=[P,X]Y+X[P,Y]$.

To obtain local derivatives, we choose at each site $i$ a complete
basis of Hermitian operators $\{P_{i\alpha}\}_{\alpha=0}^{d^2-1}$,
orthonormal with respect to the normalized trace
$d^{-1}\operatorname{Tr}$, and define the raw gradient
$\delta^{\raw}_{i\alpha}X=[P_{i\alpha},X]$.
Here $\alpha$ labels the basis direction at site $i$, and each
$P_{i\alpha}$ acts as the identity on all other sites.
For qubits, we may take the identity and the three Pauli matrices.
With this normalization, $I$ is a unit vector and
$\norm{P_{i\alpha}}\le\sqrt d$.

The collective effect of local commutator gradients can be examined as
follows.
First, let us consider basis directions at a fixed site $i$.
Define $Q_i(A):=A-(I_i/d)\otimes\operatorname{Tr}_i(A)$, where
$\operatorname{Tr}_i$ is the partial trace on site $i$.
The map $Q_i$ is the Hilbert--Schmidt orthogonal projection onto
tensor components that are nonconstant at site $i$.
For our orthonormal basis, each commutator annihilates the identity at
site $i$, while summing
over a complete orthonormal basis gives equal weight to every
traceless direction at that site, and hence
\begin{equation}\label{eq:onsite-laplacian-projection}
  \frac{1}{2d^2}\sum_\alpha {(\delta^{\raw}_{i\alpha})}^2(A)
  =Q_i(A).
\end{equation}
In the proof of Lemma~\ref{lem:onsite-counting}, we
derive~\eqref{eq:onsite-laplacian-projection} as a direct implication
of~\eqref{eq:onsite-partial-trace}.

Next, let us sum over all sites to see how the local gradients
collectively detect every nonidentity component of $W$.
Since $W=\sum_a v_a E_a$ is traceless, every nonzero
component of $W$ is counted at least once.
Using the fact that each
$\delta^{\raw}_{i\alpha}$ is Hilbert--Schmidt self-adjoint, we obtain
from~\eqref{eq:onsite-laplacian-projection}
and~\eqref{eq:interaction-normalization}
\begin{equation*}
  \begin{aligned}
    d^{-n}\sum_{i,\alpha}\operatorname{Tr}\!\left[
      {(\delta^{\raw}_{i\alpha}W)}^\dagger
      \delta^{\raw}_{i\alpha}W\right]
    &=2d^{2-n}\sum_i\operatorname{Tr}(WQ_i(W))\\
    &\ge2d^{2-n}\operatorname{Tr}(W^2)
    \ge2c_0d^2\norm{v}_2^2.
  \end{aligned}
\end{equation*}
Thus the raw gradients collectively detect every nonzero direction in
coefficient space, with a volume-independent lower bound in the
normalized Hilbert--Schmidt norm.

\paragraph*{Filtering the basis operators.}
To lower-bound the thermal variance $\operatorname{Var}_\rho(W)=\norm{W_0}_G^2$
by gradient interpolation, we need to compute gradient energies and
adjoints in the GNS inner product.
For the raw gradient, the GNS adjoint is
$B\mapsto P_{i\alpha}B-B\rho P_{i\alpha}\rho^{-1}$.
Even though $P_{i\alpha}$ acts on one spin, its modular conjugate
$\rho P_{i\alpha}\rho^{-1}=e^{-\beta H}P_{i\alpha}e^{\beta H}$
(imaginary-time evolution by $\beta$) need not have a volume-independent
locality bound at arbitrary temperature.
We first replace $P_{i\alpha}$ by the filtered basis operator
$F_{i\alpha}$ obtained with the filter of~\cite{KS22}.
The filter makes both $F_{i\alpha}$ and its modular conjugate
$\rho F_{i\alpha}^\dagger\rho^{-1}$ quasi-local, meaning that each can
be approximated by an operator on a ball with an
error decaying exponentially in the ball's radius
(Section~\ref{sec:gradients}).

We then use these filtered operators as the generators of the
derivatives
$\delta_{i\alpha}(A)=[F_{i\alpha},A]$.
The filter's modular identity expresses the GNS adjoint using only
$F_{i\alpha}$ and $F_{i\alpha}^\dagger$, so the adjoint is quasi-local as
well.
The associated Laplacian is
\begin{equation*}
  \mathcal L=\sum_{i,\alpha}\delta_{i\alpha}^\sharp\delta_{i\alpha}.
\end{equation*}
This construction supplies the self-adjointness and annihilation of the
identity needed in~\eqref{eq:gradient-variance}.

The GNS adjoint plays the role of the weighted adjoint of a classical
differential operator.
In particular, writing
$\mathcal L_{i\alpha}=\delta_{i\alpha}^\sharp\delta_{i\alpha}$, we have
\begin{equation*}
  \langle\mathcal L_{i\alpha}A,B\rangle_G
  =\langle\delta_{i\alpha}A,\delta_{i\alpha}B\rangle_G
  =\langle A,\mathcal L_{i\alpha}B\rangle_G.
\end{equation*}
This identity is the noncommutative analogue of integration by parts
(see also~\cite[Eq.~(2.6)]{JLR} for a related identity in the KMS inner
product).

To prove the norm bound
$\norm{\mathcal LW}_G^2\le (1+\beta)^{O(1)}\norm{v}_2^2$, we must
control the cross terms between Laplacian images.
Locality alone does not control thermal correlations between disjoint
observables.
Instead, GNS integration by parts transfers a full Laplacian term across
the pairing; its local approximation annihilates a distant input.
This yields spatial off-diagonal decay of
$\langle\mathcal LE_a,\mathcal LE_c\rangle_G$ and a summable row bound
without clustering (Section~\ref{sec:gram}).
For coercivity, the filter preserves the original single-site commutator
as the anti-Hermitian part of the filtered one.
Local KMS comparison and completeness of the single-site tests then
control every coefficient direction (Section~\ref{sec:coercivity}).
The Falk--Bruch inequality in Section~\ref{sec:hessian-reduction}
completes the Hessian estimate.

\paragraph*{Proof roadmap.}
Putting the pieces together, the proof of Theorem~\ref{thm:main} follows
the two-stage chain of inequalities
\begin{equation*}
  \begin{aligned}
    \frac{v^\top\nabla_\mu^2\log Z_\beta(\mu)v}{\beta^2}
    &=\mathsf B_\rho(W_0)
    \ge\frac{{\operatorname{Var}_\rho(W)}^2}
      {\operatorname{Var}_\rho(W)+2\beta\kappa^2gq\norm{v}_2^2},\\
    \operatorname{Var}_\rho(W)
    &\ge\frac{\langle W,\mathcal LW\rangle_G^2}{\norm{\mathcal LW}_G^2}
    \ge e^{-O(1+\beta)}\norm{v}_2^2.
  \end{aligned}
\end{equation*}
The first bound comes from the Falk--Bruch inequality and the local
double-commutator estimate (Lemma~\ref{lem:variance-bkm}), and the second
is gradient interpolation~\eqref{eq:gradient-variance} applied to the
filtered Laplacian $\mathcal L$ of Section~\ref{sec:gradients}.
Table~\ref{tab:proof-roadmap} summarizes the six modules of the proof,
their temperature scalings, and where each bound is established.

\begin{table}[t]
  \centering
  \small
  \setlength{\tabcolsep}{4pt}
  \caption{Summary of the proof modules establishing
    Theorem~\ref{thm:main}, with $W=\sum_a v_a E_a$, $s=1+q(\kappa-1)$,
    and $A$ supported on at most $s$ sites.%
    \label{tab:proof-roadmap}}
  \begin{tabular}{@{}lll@{}}
    \toprule
    Module & Bound or property & Reference \\
    \midrule
    Filtered Laplacian
      & GNS self-adjoint, $\mathcal LI=0$, quasi-local with
        $\ell_\beta=O(1+\beta)$
      & Sec.~\ref{sec:gradients} \\
    Laplacian image bound
      & $\norm{\mathcal LW}_G^2\le O((1+\beta)^{5D+4})\norm{v}_2^2$
      & Prop.~\ref{prop:gram} \\
    Local KMS bound
      & $\norm{A}_K^2\ge e^{-O(1+\beta)}d^{-n}\norm{A}_F^2$
      & Lem.~\ref{lem:kms} \\
    Coercivity
      & $\langle W,\mathcal LW\rangle_G\ge e^{-O(1+\beta)}\norm{v}_2^2$
      & Prop.~\ref{prop:energy} \\
    Thermal variance
      & $\operatorname{Var}_\rho(W)\ge e^{-O(1+\beta)}\norm{v}_2^2$
      & Eq.~\eqref{eq:variance-lower-bound} \\
    Hessian / BKM
      & $\nabla_\mu^2\log Z_\beta(\mu)\succeq \beta^2e^{-O(1+\beta)}I_m$
      & Lem.~\ref{lem:variance-bkm}, Thm.~\ref{thm:main} \\
    \bottomrule
  \end{tabular}
\end{table}

\section{Quasi-local gradients and their associated Laplacian}%
\label{sec:gradients}
The interpolation inequality requires a self-adjoint Laplacian that
annihilates constants.
Its norm estimate also requires spatial locality.
We first construct the filtered single-site basis operators and prove
their spatial truncation bound.
Their modular identity then determines the GNS adjoints of the
commutator gradients.
Pairing each gradient with its adjoint gives the Laplacian, and the
estimates for the filtered operators give its local approximations.

\subsection{Filtered basis operators and their quasi-locality}
Recall from Section~\ref{sec:gradient-interpolation} the on-site Hermitian
basis ${\{P_{i\alpha}\}}_{\alpha=0}^{d^2-1}$ at each site, orthonormal for
the normalized trace, with $\norm{P_{i\alpha}}\le\sqrt d$.
We take $P_{i0}=I$ (for qubits, $I,X,Y,Z$).
These auxiliary operators do not change the interaction coefficients of
$H$.
As noted in Section~\ref{sec:gradient-interpolation}, the raw commutator
gradient $A\mapsto[P,A]$ for a Hermitian basis operator $P=P_{i\alpha}$
has GNS adjoint
\begin{equation}\label{eq:raw-adjoint}
  B\longmapsto PB-B\rho P\rho^{-1}.
\end{equation}
In the energy eigenbasis,
${(\rho P\rho^{-1})}_{jk}=e^{-\beta(\varepsilon_j-\varepsilon_k)}P_{jk}$,
so the imaginary-time evolution $\rho P\rho^{-1}=e^{-\beta H}Pe^{\beta H}$
can amplify large energy differences and need not satisfy a
volume-independent quasi-local bound at arbitrary temperature.
Real-time evolution is unitary and, by Theorem~\ref{thm:lr}, spreads at
bounded speed.
Imaginary-time evolution is not norm preserving.
For a local operator $A$, the nested-commutator series
\begin{equation*}
  e^{-zH}Ae^{zH}=\sum_{k\ge0}\frac{{(-z)}^k}{k!}\operatorname{ad}_H^k(A)
\end{equation*}
is controlled by Lemma~\ref{lem:local-commutators} only for $|z|$ below a
threshold that depends on $g$, $\kappa$, and the support size of $A$.
In one dimension, Araki~\cite{Araki69} showed that these evolutions remain
bounded and quasi-local for all complex times.
In higher dimensions, however, such complex-time locality can fail
beyond this threshold~\cite{Bouch}.
The purpose of filtering is to obtain volume-independent quasi-locality
bounds for the filtered operator and for the modular conjugate appearing
in its GNS adjoint simultaneously.
We therefore seek a filtered operator $F=f(\operatorname{ad}_H)P$ with the
following properties.
\begin{itemize}
  \item The filtered operator must satisfy the \textit{recovery identity}
  \begin{equation}\label{eq:recover-info}
    F+F^\dagger=2P,
  \end{equation}
  so that the filtered gradients still detect all commutators.
  \item Both $F$ and $\rho F^\dagger\rho^{-1}$ must be quasi-local, since
  the latter enters the GNS adjoint of $[F,\cdot]$ (as verified in
  Lemma~\ref{lem:gns-laplacian}).
\end{itemize}

For Hermitian $P$, we have $P_{jk}=\overline{P_{kj}}$.
Since $F_{jk}=f(\varepsilon_j-\varepsilon_k)P_{jk}$, taking the adjoint
gives
\begin{equation*}
  {(F^\dagger)}_{jk}
  =\overline{F_{kj}}
  =\overline{f(\varepsilon_k-\varepsilon_j)}P_{jk}.
\end{equation*}
Hence~\eqref{eq:recover-info} translates into
\begin{equation*}
  \bigl[f(\varepsilon_j-\varepsilon_k)
    +\overline{f(\varepsilon_k-\varepsilon_j)}\bigr]P_{jk}=2P_{jk}.
\end{equation*}
It suffices to choose $f(x)+\overline{f(-x)}=2$.
The modular conjugate has matrix entries
\begin{equation*}
  {(\rho F^\dagger\rho^{-1})}_{jk}
  =e^{-\beta(\varepsilon_j-\varepsilon_k)}
    \overline{f(\varepsilon_k-\varepsilon_j)}P_{jk}.
\end{equation*}
Suitable decay estimates for the Fourier transforms of $f(x)$ and of the
modular-conjugate weight $e^{-\beta x}\overline{f(-x)}$, combined with the
Lieb--Robinson bound, therefore control the quasi-locality of $F$ and
$\rho F^\dagger\rho^{-1}$.

We choose the Glauber weight
\begin{equation*}
  f_\beta(x)=\frac{2}{1+e^{\beta x}},
\end{equation*}
which satisfies both $f_\beta(x)+f_\beta(-x)=2$ and the self-duality
relation $e^{-\beta x}f_\beta(-x)=f_\beta(x)$.
This is the modularly conjugated filter of Kuwahara and
Saito~\cite[Appendix~D.6, Eqs.~(D69)--(D74)]{KS22}.
For $P=P_{i\alpha}$, its entries in the energy eigenbasis are
\begin{equation}\label{eq:filter-entries}
  F_{jk}=\frac{2p_j}{p_j+p_k}P_{jk}.
\end{equation}
Thus $F+F^\dagger=2P$, and the self-duality keeps only $F$ and $F^\dagger$
in the GNS adjoint without introducing a second filtered operator.

\begin{remark}[Alternative filters]
  Other filters also satisfy the recovery and quasi-locality criteria.
  For instance, $f(x)=1-\operatorname{erf}(\beta x/2)$, where
  $\operatorname{erf}(y)=\frac{2}{\sqrt\pi}\int_0^y e^{-z^2}\,dz$, has
  Fourier transform
  $\delta_0(t)+\frac{i}{\pi}\operatorname{pv}(e^{-t^2/\beta^2}/t)$ (with
  the principal value from~\eqref{eq:principal-value}), while its
  modular-conjugate weight $e^{-\beta x}[1+\operatorname{erf}(\beta x/2)]$
  has Fourier transform $e^{{(1+it/\beta)}^2}/[\pi(\beta+it)]$.
  Away from $t=0$, both decay as $O(e^{-t^2/\beta^2})$, faster than any
  exponential; we use the Glauber weight above because its self-duality
  simplifies the GNS adjoints.
\end{remark}

We now use the Fourier representation and the Lieb--Robinson bound to
explicitly quantify the locality of the Glauber filter.

Recall from Section~\ref{sec:spatial-truncation} the spatial truncation
$T_{i,r}=T_{B(i,r)}$ onto the radius-$r$ ball centered at site $i$.
The next lemma bounds the truncation error when a filtered basis
operator is restricted to this ball.

\begin{lemma}[Quasi-locality of filtered basis operators]%
  \label{lem:filtered-probe-locality}
  For every filtered basis operator
  $F=F_{i\alpha}$ and every integer $r\ge0$,
  \begin{equation}\label{eq:filter-truncation-error}
    \norm{F-T_{i,r}F}\le O(\beta)e^{-r/\ell_\beta},
  \end{equation}
  where the localization length is $\ell_\beta=4+8\upsilon\beta/\pi$
  and $\upsilon$ is the Lieb--Robinson velocity in Theorem~\ref{thm:lr}.
  We also have $\norm{F}\le\sqrt d(1+\beta g)$.
  The same norm and truncation bounds hold for $F^\dagger$.
\end{lemma}
\begin{proof}
  The weight $f_\beta(x)=1-\tanh(\beta x/2)$ is the Glauber weight.
  With the Fourier convention fixed in the preliminaries, its
  distributional transform is
  $\delta_0(t)+(i/\beta)\operatorname{pv}\operatorname{csch}(\pi t/\beta)$,
  with the principal value defined in~\eqref{eq:principal-value}.
  We apply the identity
  \begin{equation*}
    \frac{2}{\beta}\int_0^\infty\frac{\sin(tx)}{\sinh(\pi t/\beta)}\,dt
    =\tanh(\beta x/2)
  \end{equation*}
  to each energy difference $x=\varepsilon_j-\varepsilon_k$ and obtain
  \begin{equation}\label{eq:filter-real-time}
    F=P+\frac{i}{\beta}\int_0^\infty
    \frac{e^{itH}Pe^{-itH}-e^{-itH}Pe^{itH}}{\sinh(\pi t/\beta)}\,dt,
  \end{equation}
  as in~\cite[Eqs.~(D69)--(D74)]{KS22}.
  For $t\ge0$, integrating the derivative of $e^{iuH}Pe^{-iuH}$ gives
  \begin{equation}\label{eq:probe-time-difference}
    e^{itH}Pe^{-itH}-e^{-itH}Pe^{itH}
    =i\int_{-t}^t e^{iuH}[H,P]e^{-iuH}\,du.
  \end{equation}
  In particular, the numerator in~\eqref{eq:filter-real-time} has norm at
  most $2t\norm{[H,P]}$, so the integral converges absolutely near zero.
  Since $\norm{[H,P]}\le2g\sqrt d$ and
  $\int_0^\infty t/\sinh(\pi t/\beta)\,dt=\beta^2/4$, the integral
  representation gives
  \begin{equation*}
    \norm{F}\le\norm{P}+\frac{2\norm{[H,P]}}{\beta}
    \int_0^\infty\frac{t\,dt}{\sinh(\pi t/\beta)}
    \le\sqrt d(1+\beta g).
  \end{equation*}

  Let $\upsilon$ be the velocity in Theorem~\ref{thm:lr}, and set
  $s=1+q(\kappa-1)$.
  We first bound the truncation error of the numerator
  in~\eqref{eq:filter-real-time}.
  Because $P$ acts only on site $i$, it commutes with every $E_a$ for
  which $i\notin S_a$, so $[H,P]=\sum_{a:i\in S_a}\mu_a[E_a,P]$.
  Hence $[H,P]$ is supported on the union $X$ of the at most $q$ supports
  containing $i$.
  Each of these supports has at most $\kappa-1$ sites other than $i$ and
  diameter at most $r_0$, so $|X|\le s$ and $X\subset B(i,r_0)$.
  Moreover, $\norm{[H,P]}\le2\norm{P}\sum_{a:i\in S_a}|\mu_a|\le2g\sqrt d$.
  Applying $I-T_{i,r}$ to~\eqref{eq:probe-time-difference}, we obtain
  \begin{equation*}
    (I-T_{i,r})(e^{itH}Pe^{-itH}-e^{-itH}Pe^{itH})
    =i\int_{-t}^t(I-T_{i,r})\bigl(e^{iuH}[H,P]e^{-iuH}\bigr)\,du.
  \end{equation*}
  We bound the integrand in two ways.
  The truncation estimate~\eqref{eq:real-time-locality}, applied with
  $A_X=[H,P]$, bounds it by
  $4g\sqrt d\,se^{r_0/2}S(1/2)e^{\upsilon|u|-r/2}$.
  Since $T_{i,r}$ is a contraction, it is also bounded by
  $2\norm{[H,P]}\le4g\sqrt d$.
  Using $|u|\le t$ and integrating over an interval of length $2t$, we
  obtain, for $t\ge0$,
  \begin{equation}\label{eq:lieb-robinson-truncation-residual}
    \norm{(I-T_{i,r})(e^{itH}Pe^{-itH}-e^{-itH}Pe^{itH})}
    \le O(t)\min\{e^{\upsilon t-r/2},1\}.
  \end{equation}
  Since $P$ acts only on site $i$, we have $(I-T_{i,r})P=0$ for every
  integer $r\ge0$.
  Applying $I-T_{i,r}$ to~\eqref{eq:filter-real-time} therefore leaves
  only the integral term.
  We apply Lemma~\ref{lem:time-splitting} to this term with
  \begin{equation*}
    X(t)=\frac{i}{t}\bigl(e^{itH}Pe^{-itH}-e^{-itH}Pe^{itH}\bigr),
    \qquad
    \eta(t)=\frac{t}{\beta\sinh(\pi t/\beta)}
  \end{equation*}
  for $t>0$, and with $X(t)=0$ and $\eta(t)=0$ for $t\le0$.
  The family $X$ is bounded by $2\norm{[H,P]}$, and $\eta$ is integrable.
  By~\eqref{eq:lieb-robinson-truncation-residual},
  hypothesis~\eqref{eq:time-splitting-hypothesis} holds with
  $a_1=a_2=8g\sqrt d\,s e^{r_0}S(1/2)$.
  Hence
  \begin{equation*}
    \norm{F-T_{i,r}F}
    \le\frac{a_1}{\beta}\left(
      e^{-r/4}\int_0^{r/(4\upsilon)}\frac{t\,dt}{\sinh(\pi t/\beta)}
      +\int_{r/(4\upsilon)}^\infty\frac{t\,dt}{\sinh(\pi t/\beta)}\right).
  \end{equation*}
  For the first integral, we use
  $\int_0^\infty t/\sinh(\pi t/\beta)\,dt=\beta^2/4$.
  For the second integral, we use the bound
  \begin{equation*}
    \sinh x=2\sinh(x/2)\cosh(x/2)\ge xe^{x/2}/2,\qquad x\ge0.
  \end{equation*}
  Substituting $x=\pi t/\beta$, we obtain for every $T\ge0$
  \begin{equation*}
    \frac{1}{\beta}\int_T^\infty\frac{t\,dt}{\sinh(\pi t/\beta)}
    \le\frac{2\beta}{\pi^2}\int_{\pi T/\beta}^\infty e^{-x/2}\,dx
    \le\beta e^{-\pi T/(2\beta)}.
  \end{equation*}
  Together these yield
  \begin{equation*}
    \norm{F-T_{i,r}F}
    \le a_1\beta
      \left(e^{-r/4}+e^{-\pi r/(8\upsilon\beta)}\right).
  \end{equation*}
  Since $\ell_\beta\ge\max\{4,8\upsilon\beta/\pi\}$, both terms
  in parentheses are at most $e^{-r/\ell_\beta}$.
  This proves~\eqref{eq:filter-truncation-error}.
  Taking adjoints commutes with $T_{i,r}$ and preserves the operator norm.
\end{proof}

\subsection{Filtered gradients and the associated Laplacian}
For each Glauber-filtered operator, the modular conjugate of $F^\dagger$
is
$F$ itself.
Indeed, by~\eqref{eq:filter-entries} and Hermiticity of $P$,
${(F^\dagger)}_{jk}=\overline{F_{kj}}=2p_k P_{jk}/(p_j+p_k)$, and
conjugation by $\rho$ multiplies the $(j,k)$ entry by $p_j/p_k$.
This gives
\begin{equation}\label{eq:filter-modular-identities}
  \rho F^\dagger\rho^{-1}=F.
\end{equation}
For each filtered operator, we use the commutator with $F_{i\alpha}$ as a
derivative, $\delta_{i\alpha}(A)=[F_{i\alpha},A]$.
Like the raw commutator, it annihilates the identity and obeys the
product rule.
Proposition~\ref{prop:laplacian-locality} below shows that it is
quasi-local.
For Hermitian $A$, the recovery identity~\eqref{eq:recover-info} gives
\begin{equation*}
  \frac{\delta_{i\alpha}(A)-\delta_{i\alpha}(A)^\dagger}{2}
  =[P_{i\alpha},A].
\end{equation*}
We use this identity in Section~\ref{sec:coercivity} to recover the
original single-site test from the filtered gradient.

The interpolation argument of Section~\ref{sec:gradient-interpolation}
also requires the GNS adjoint of $\delta_{i\alpha}$.
Replacing $P$ by $F_{i\alpha}$ in the computation
behind~\eqref{eq:raw-adjoint} shows that the GNS adjoint of
$\delta_{i\alpha}$ is
$B\mapsto F_{i\alpha}^\dagger B-B\rho F_{i\alpha}^\dagger\rho^{-1}$ (see
the proof of Lemma~\ref{lem:gns-laplacian} below).
By~\eqref{eq:filter-modular-identities}, the modular conjugate in the
second term is $F_{i\alpha}$, so we define
\begin{equation*}
  \delta_{i\alpha}^{\sharp}(B)=F_{i\alpha}^\dagger B-BF_{i\alpha}.
\end{equation*}
In contrast with~\eqref{eq:raw-adjoint}, this formula involves only
$F_{i\alpha}$ and $F_{i\alpha}^\dagger$, which are both quasi-local by
Lemma~\ref{lem:filtered-probe-locality}.
This is the reason for filtering the basis operators.
Writing $\mathcal L_{i\alpha}=\delta_{i\alpha}^{\sharp}\delta_{i\alpha}$,
we define the associated Laplacian by
\begin{equation}\label{eq:gradient-energy-operator}
  \mathcal L=\sum_{i,\alpha}\delta_{i\alpha}^{\sharp}\delta_{i\alpha}.
\end{equation}
The sum includes the identity basis operator, whose contribution is
zero.

The modular identity and cyclicity of the trace identify the explicit map
$\delta_{i\alpha}^{\sharp}$ as the GNS adjoint of $\delta_{i\alpha}$.
Consequently, the quadratic form of $\mathcal L$ is a sum of squared
gradient norms, as recorded below.
\begin{lemma}[GNS adjoints and the Laplacian quadratic form]%
  \label{lem:gns-laplacian}
  Each $\mathcal L_{i\alpha}$ is GNS self-adjoint, with
  $\langle A,\mathcal L_{i\alpha}A\rangle_G\ge0$ for every $A$.
  For every operator $A$,
  \begin{equation}\label{eq:gradient-energy}
    \langle A,\mathcal LA\rangle_G=\sum_{i,\alpha}\norm{[F_{i\alpha},A]}_G^2.
  \end{equation}
  Moreover, $\mathcal L_{i\alpha}I=0$, and therefore
  $\operatorname{Tr}(\rho\mathcal LA)=0$ for every operator $A$.
\end{lemma}
\begin{proof}
  Fix $i,\alpha$ and abbreviate $F=F_{i\alpha}$ and
  $\delta=\delta_{i\alpha}$.
  For operators $A,B$, expanding the commutator gives
  \begin{equation*}
    \langle\delta A,B\rangle_G
    =\operatorname{Tr}\bigl(\rho{(FA-AF)}^\dagger B\bigr)
    =\operatorname{Tr}(\rho A^\dagger F^\dagger B)
      -\operatorname{Tr}(\rho F^\dagger A^\dagger B).
  \end{equation*}
  The first term already has the form
  $\operatorname{Tr}(\rho A^\dagger\,\cdot\,)$.
  In the second term, cyclicity of the trace moves $\rho F^\dagger$ to the
  right, and inserting $\rho^{-1}\rho=I$ restores the weight $\rho$ on the
  left, so
  \begin{equation*}
    \operatorname{Tr}(\rho F^\dagger A^\dagger B)
    =\operatorname{Tr}(A^\dagger B\rho F^\dagger)
    =\operatorname{Tr}\bigl(\rho A^\dagger B\rho F^\dagger\rho^{-1}\bigr).
  \end{equation*}
  Combining the two terms and using~\eqref{eq:filter-modular-identities}
  gives
  \begin{equation*}
    \langle\delta A,B\rangle_G
    =\operatorname{Tr}\!\left(\rho A^\dagger
      (F^\dagger B-B\rho F^\dagger\rho^{-1})\right)
    =\operatorname{Tr}\bigl(\rho A^\dagger(F^\dagger B-BF)\bigr)
    =\langle A,\delta^\sharp B\rangle_G.
  \end{equation*}
  Hence $\delta^\sharp$ is the GNS adjoint of $\delta$.
  Thus $\mathcal L_{i\alpha}=\delta^\sharp\delta$ is GNS self-adjoint and
  positive semidefinite, with quadratic form $\norm{\delta A}_G^2$.
  Summing over $i,\alpha$ proves~\eqref{eq:gradient-energy}.
  Finally, $\delta I=0$ implies $\mathcal L_{i\alpha}I=0$, and
  self-adjointness gives
  \begin{equation*}
    \operatorname{Tr}(\rho\mathcal LA)
    =\langle I,\mathcal LA\rangle_G
    =\langle\mathcal LI,A\rangle_G=0.
  \end{equation*}
\end{proof}

To localize these maps, we first truncate the filtered operator itself by
setting $F_{i\alpha}^{(r)}:=T_{i,r}(F_{i\alpha})$.
We then use this same truncated operator in both factors of the
Laplacian.
Explicitly, set $\delta_{i\alpha}^{(r)}(A)=[F_{i\alpha}^{(r)},A]$,
\begin{equation*}
  \delta_{i\alpha}^{\sharp,(r)}(A)
  ={(F_{i\alpha}^{(r)})}^\dagger A-AF_{i\alpha}^{(r)},
  \qquad
  \mathcal L_{i\alpha}^{(r)}
  =\delta_{i\alpha}^{\sharp,(r)}\delta_{i\alpha}^{(r)}.
\end{equation*}
Here $\delta_{i\alpha}^{\sharp,(r)}$ is the spatial truncation of
$\delta_{i\alpha}^{\sharp}$, not the GNS adjoint of
$\delta_{i\alpha}^{(r)}$.
The following proposition transfers the truncation error of the filtered
operators to these maps.

\begin{proposition}[Quasi-locality of the gradients and Laplacian]%
  \label{prop:laplacian-locality}
  For every integer $r\ge0$, the maps $\delta_{i\alpha}^{(r)}$,
  $\delta_{i\alpha}^{\sharp,(r)}$, and $\mathcal L_{i\alpha}^{(r)}$
  act only on $B(i,r)$ (as the identity superoperator outside $B(i,r)$),
  and $\mathcal L_{i\alpha}^{(r)}I=0$.
  For $\mathcal T=\delta_{i\alpha}$ or $\delta_{i\alpha}^{\sharp}$,
  we have
  \begin{equation*}
    \norm{\mathcal T}_{\infty\to\infty}\le2\sqrt d(1+\beta g),
    \qquad
    \norm{\mathcal T-\mathcal T^{(r)}}_{\infty\to\infty}
    \le O(\beta)e^{-r/\ell_\beta}.
  \end{equation*}
  The Laplacian terms satisfy
  \begin{equation}\label{eq:energy-map-locality}
    \norm{\mathcal L_{i\alpha}}_{\infty\to\infty}\le 4d(1+\beta g)^2,
    \qquad
    \norm{\mathcal L_{i\alpha}-\mathcal L_{i\alpha}^{(r)}}_{\infty\to\infty}
    \le O(\beta(1+\beta))e^{-r/\ell_\beta},
  \end{equation}
  where $\ell_\beta$ is the localization length in
  Lemma~\ref{lem:filtered-probe-locality}.
\end{proposition}
\begin{proof}
  Fix $i,\alpha$ and abbreviate $F=F_{i\alpha}$, $F_r=T_{i,r}F$, and
  $E=F-F_r$.
  The partial-trace average $T_{i,r}$ is a contraction in operator norm,
  so Lemma~\ref{lem:filtered-probe-locality} gives
  $\norm{F_r}\le\norm{F}\le\sqrt d(1+\beta g)$.
  Applying the same lemma gives $\norm{E}\le O(\beta)e^{-r/\ell_\beta}$.
  For every $A$, $\norm{[F,A]}\le2\norm{F}\norm{A}$ and
  $\norm{F^\dagger A-AF}\le2\norm{F}\norm{A}$.
  Replacing $F$ by $E$ proves the two truncation bounds for the
  gradients.

  For the Laplacian, we expand the difference as
  \begin{equation*}
    (\mathcal L_{i\alpha}-\mathcal L_{i\alpha}^{(r)})A
    =E^\dagger[F,A]+F_r^\dagger[E,A]-[E,A]F-[F_r,A]E.
  \end{equation*}
  Since $\norm{[A,B]}\le 2\norm{A}\norm{B}$ for any two operators $A,B$,
  the right-hand side has norm at most
  $4(\norm{F}+\norm{F_r})\norm{E}\norm{A}
  \le8\sqrt d(1+\beta g)\norm{E}\norm{A}$.
  Substituting the bounds above proves~\eqref{eq:energy-map-locality}.
  The estimate
  $\norm{\mathcal L_{i\alpha}}_{\infty\to\infty}\le4\norm{F}^2$ gives
  the stated norm bound.
  All truncated factors are supported on $B(i,r)$, and
  $\delta_{i\alpha}^{(r)}I=0$, proving the remaining assertions.
\end{proof}

\section{Proof of the strong-convexity bound}\label{sec:gram}
We now prove Theorem~\ref{thm:main} following the gradient
interpolation strategy outlined in
Section~\ref{sec:gradient-interpolation}.
In Section~\ref{sec:hessian-reduction}, we reduce the desired Hessian
lower bound to a lower bound on the thermal variance.
We then establish two estimates for the filtered Laplacian constructed
in Section~\ref{sec:gradients}. In Section~\ref{sec:laplacian-images},
we prove a volume-independent norm bound on the Laplacian images.
In Section~\ref{sec:coercivity}, we prove a coercivity bound on the
interaction subspace using a local KMS comparison, which we prove in
Section~\ref{sec:local-kms-proof}.
Finally, in Section~\ref{sec:proof-completion}, we combine the two
estimates through gradient interpolation to complete the proof.

\subsection{Lower-bounding the Hessian by the variance}%
\label{sec:hessian-reduction}
For $W=\sum_a v_a E_a$, recall $W_0=W-\operatorname{Tr}(\rho W)I$.
The Hessian is $\beta^2$ times the BKM covariance~\cite{PT93},
\begin{equation}\label{eq:hessian-bkm-identity}
  v^\top\nabla_\mu^2\log Z_\beta(\mu)\,v=\beta^2\mathsf B_\rho(W_0).
\end{equation}
Along the coefficient direction $v$, put $H(t)=H+tW$ and
$\rho(t)=e^{-\beta H(t)}/Z_\beta(\mu+tv)$.
Duhamel's formula gives
\begin{equation*}
  \frac{d}{dt}e^{-\beta H(t)}
  =-\beta\int_0^1e^{-(1-u)\beta H(t)}We^{-u\beta H(t)}\,du.
\end{equation*}
Taking the trace and using cyclicity yields
$\frac{d}{dt}\log Z_\beta(\mu+tv)=-\beta\operatorname{Tr}(\rho(t)W)$.
Differentiating once more at $t=0$ with Duhamel's formula gives
\begin{equation*}
  v^\top\nabla_\mu^2\log Z_\beta(\mu)\,v
  =\beta^2\left[\int_0^1\operatorname{Tr}(\rho^u W\rho^{1-u}W)\,du
    -{(\operatorname{Tr}(\rho W))}^2\right]
  =\beta^2\mathsf B_\rho(W_0),
\end{equation*}
which proves~\eqref{eq:hessian-bkm-identity}.

It therefore suffices to lower-bound $\mathsf B_\rho(W_0)$.
The next lemma reduces this task to the ordinary variance controlled by
gradient interpolation.
\begin{lemma}[Variance lower bound for the BKM covariance]%
  \label{lem:variance-bkm}
  For $W=\sum_a v_a E_a$ with $v\ne0$,
  \begin{equation}\label{eq:variance-bkm-reduction}
    \mathsf B_\rho(W_0)\ge
    \frac{{\operatorname{Var}_\rho(W)}^2}
      {\operatorname{Var}_\rho(W)+2\beta\kappa^2gq\norm{v}_2^2}.
  \end{equation}
\end{lemma}
\begin{proof}
  By Lemma~\ref{lem:falk-bruch}, it remains to bound the double
  commutator $\operatorname{Tr}\rho[W,[\beta H,W]]$.
  Expanding $H=\sum_b \mu_b E_b$ and $W=\sum_a v_a E_a$ gives
  \begin{equation*}
    [W,[H,W]]=\sum_{a,c}v_a v_c\sum_b\mu_b[E_a,[E_b,E_c]].
  \end{equation*}
  Disjoint supports commute.
  Thus a summand vanishes unless $S_b\cap S_c\ne\varnothing$ and
  $S_a\cap(S_b\cup S_c)\ne\varnothing$; moreover,
  $\norm{[E_a,[E_b,E_c]]}\le4$.
  Define the nonnegative matrix
  \begin{equation*}
    M_{ac}=4\sum_b|\mu_b|
    \mathbf1_{S_b\cap S_c\ne\varnothing}
    \mathbf1_{S_a\cap(S_b\cup S_c)\ne\varnothing}.
  \end{equation*}
  By the triangle inequality and the support conditions above,
  \begin{equation*}
    \begin{aligned}
      \norm{[W,[H,W]]}
      &\le \sum_{a,c}|v_a||v_c|\sum_b|\mu_b|\norm{[E_a,[E_b,E_c]]}\\
      &\le 4\sum_{a,c}|v_a||v_c|
        \sum_{\substack{b:S_b\cap S_c\ne\varnothing\\
          S_a\cap(S_b\cup S_c)\ne\varnothing}}|\mu_b|
       =\sum_{a,c}|v_a|M_{ac}|v_c|.
    \end{aligned}
  \end{equation*}
  For any set $X$, the overlap and strength assumptions imply
  $\#\{a:S_a\cap X\ne\varnothing\}\le q|X|$ and
  $\sum_{b:S_b\cap X\ne\varnothing}|\mu_b|\le g|X|$.
  Consequently, for fixed $c$, summing first over $a$ gives
  \begin{equation*}
    \sum_a M_{ac}
    \le4\sum_{b:S_b\cap S_c\ne\varnothing}|\mu_b|\,q|S_b\cup S_c|
    \le8\kappa^2gq.
  \end{equation*}
  Indeed, a term $b$ contributes only if $S_b\cap S_c\ne\varnothing$.
  For such $b$, the overlap bound with $X=S_b\cup S_c$ shows that at most
  $q|S_b\cup S_c|$ indices $a$ satisfy
  $S_a\cap(S_b\cup S_c)\ne\varnothing$, which gives the first inequality.
  Since $|S_b\cup S_c|\le2\kappa$, the strength bound with $X=S_c$,
  namely $\sum_{b:S_b\cap S_c\ne\varnothing}|\mu_b|\le g|S_c|\le g\kappa$,
  gives the second.
  For a row sum, split the condition that $S_a$ meets $S_b\cup S_c$
  according to which support it meets.
  Bounding the first contribution by summing over $c$ first and the
  second by summing over $b$ first yields
  \begin{equation*}
    \begin{aligned}
      \sum_c M_{ac}
      &\le4\sum_{b:S_b\cap S_a\ne\varnothing}|\mu_b|
          \#\{c:S_c\cap S_b\ne\varnothing\}
        +4\sum_{c:S_c\cap S_a\ne\varnothing}
          \sum_{b:S_b\cap S_c\ne\varnothing}|\mu_b|\\
      &\le4(\kappa g)(\kappa q)+4(\kappa q)(\kappa g)
        =8\kappa^2gq.
    \end{aligned}
  \end{equation*}
  The Schur test (Lemma~\ref{lem:schur}) now gives
  $\norm{M}\le8\kappa^2gq$.
  Since the vector ${(|v_a|)}_a$ has Euclidean norm $\norm{v}_2$, we obtain
  \begin{equation}\label{eq:double-commutator-bound}
    0\le\operatorname{Tr}\rho[W,[\beta H,W]]\le\beta\norm{[W,[H,W]]}
    \le8\beta\kappa^2gq\norm{v}_2^2.
  \end{equation}
  Substituting~\eqref{eq:double-commutator-bound} into
  Lemma~\ref{lem:falk-bruch} proves~\eqref{eq:variance-bkm-reduction}.
\end{proof}

\subsection{A volume-independent bound on the Laplacian images}%
\label{sec:laplacian-images}

Define the Gram matrix
$K_{ac}=\langle\mathcal LE_a,\mathcal LE_c\rangle_G$.
Since $\mathcal L$ is linear, $\mathcal LW=\sum_a v_a\mathcal LE_a$.
Expanding the GNS norm by sesquilinearity of $\langle\cdot,\cdot\rangle_G$
gives
\begin{equation}\label{eq:gram-quadratic-form}
  \norm{\mathcal LW}_G^2
  =\sum_{a,c}\overline{v_a}v_c\langle\mathcal LE_a,\mathcal LE_c\rangle_G
  =v^\dagger Kv,
\end{equation}
where $v^\dagger=v^\top$ because $v$ is real.
As a Gram matrix, $K$ is Hermitian and positive semidefinite.
Spatial decay of $K_{ac}$ will give a uniform bound on its absolute row
sums.
The Schur test (Lemma~\ref{lem:schur}) then bounds $\norm{K}$, and
hence the quadratic form $v^\dagger Kv$, independently of the number of
interaction coefficients.

\begin{proposition}[Spatial Gram-matrix bound]\label{prop:gram}
  Let $\mathcal L=\sum_{i,\alpha}\mathcal L_{i\alpha}$ be the filtered
  Laplacian of~\eqref{eq:gradient-energy-operator}, with local
  approximations $\mathcal L_{i\alpha}^{(r)}$ from
  Proposition~\ref{prop:laplacian-locality}.
  For $K_{ac}=\langle\mathcal LE_a,\mathcal LE_c\rangle_G$, we have
  \begin{equation*}
    |K_{ac}|
    \le O((1+\beta)^{4D+4})e^{-\operatorname{dist}(S_a,S_c)/(32\ell_\beta)},
    \quad
    \sup_a\sum_c|K_{ac}|\le O((1+\beta)^{5D+4}).
  \end{equation*}
  Consequently, for every $v\in\mathbb R^m$ and $W=\sum_a v_a E_a$,
  \begin{equation}\label{eq:gram-operator-bound}
    \norm{\mathcal LW}_G^2\le O((1+\beta)^{5D+4})\norm{v}_2^2.
  \end{equation}
  Here $\ell_\beta$ is the localization length in
  Lemma~\ref{lem:filtered-probe-locality}.
\end{proposition}

\begin{proof}
  \emph{Bounding and approximating each Laplacian image.}
  Let $A_X$ be supported on $X$ and set $\ell=\operatorname{dist}(i,X)$.
  For $\ell\ge1$, Proposition~\ref{prop:laplacian-locality} ensures that
  $\mathcal L_{i\alpha}^{(\ell-1)}$ acts only on $B(i,\ell-1)$ and
  annihilates the identity. Since this ball is disjoint from $X$,
  $\mathcal L_{i\alpha}^{(\ell-1)}A_X=0$.
  We therefore apply the truncation bound in~\eqref{eq:energy-map-locality}
  at radius $\ell-1$. For $\ell=0$, we use the norm bound in the same
  proposition. Thus
  \begin{equation}\label{eq:local-map-action}
    \norm{\mathcal L_{i\alpha}A_X}
    \le \begin{cases}
      4d(1+\beta g)^2\norm{A_X}, & \ell=0,\\
      O(\beta(1+\beta))e^{-\ell/\ell_\beta}\norm{A_X}, & \ell\ge1,
    \end{cases}
  \end{equation}
  where we used $e^{1/\ell_\beta}\le e^{1/4}$.
  Recall the lattice sum $S(t)=\sum_{z\in\mathbb Z^D}e^{-t|z|_1}$ for $t>0$.
  Since $\operatorname{dist}(i,S_c)$ is the distance to the nearest
  site in $S_c$, the largest exponential over $x\in S_c$ is bounded
  by their sum. Thus
  \begin{equation*}
    \sum_i e^{-t\operatorname{dist}(i,S_c)}
    \le\sum_{x\in S_c}\sum_i e^{-t\operatorname{dist}(i,x)}
    \le |S_c|S(t)\le\kappa S(t).
  \end{equation*}
  Applying~\eqref{eq:local-map-action} with $A_X=E_c$ and summing
  over the $d^2$ basis directions at each site, we separate the
  at most $\kappa$ sites in $S_c$ from those outside $S_c$ to obtain
  \begin{equation}\label{eq:gram-column-norm}
    \norm{\mathcal LE_c}
    \le O((1+\beta)^2)
      +O(\beta(1+\beta))S(1/\ell_\beta).
  \end{equation}
  Applying~\eqref{eq:lattice-sum-bound} with $b=1$, we obtain
  $\norm{\mathcal LE_c}\le O((1+\beta)^{D+2})$.
  For every integer $r\ge2$, set $R=\lfloor r/2\rfloor$ and define
  \begin{equation*}
    \mathcal L_{\near}^{c}(r)
    :=\sum_{\operatorname{dist}(i,S_c)\le R,\alpha}
      \mathcal L_{i\alpha}^{(R)}.
  \end{equation*}
  For each $i$ in this sum, $B(i,R)$ lies in $B(S_c,2R)\subseteq B(S_c,r)$,
  so $\mathcal L_{\near}^{c}(r)E_c$ is supported on $B(S_c,r)$.

  We estimate the contribution from the discarded terms and the truncation
  error in the remaining terms separately.
  For the discarded terms, we split the exponential
  in~\eqref{eq:local-map-action} into two equal factors.
  We bound one using the distance threshold $R$ and sum the other as
  above,
  \begin{equation*}
    \begin{aligned}
      \sum_{\operatorname{dist}(i,S_c)>R}
        e^{-\operatorname{dist}(i,S_c)/\ell_\beta}
      &\le e^{-R/(2\ell_\beta)}
        \sum_i e^{-\operatorname{dist}(i,S_c)/(2\ell_\beta)}\\
      &\le \kappa e^{-R/(2\ell_\beta)}S(1/(2\ell_\beta)).
    \end{aligned}
  \end{equation*}
  The remaining terms are centered in $B(S_c,R)$, which contains at most
  $\kappa(2R+1)^D$ sites. For each such site $i$ and each $\alpha$,
  we use~\eqref{eq:energy-map-locality} and $\norm{E_c}\le1$ to obtain
  \begin{equation*}
    \norm{(\mathcal L_{i\alpha}-\mathcal L_{i\alpha}^{(R)})E_c}
    \le O(\beta(1+\beta))e^{-R/\ell_\beta}.
  \end{equation*}
  Combining these estimates, we obtain
  \begin{equation}\label{eq:gram-column-truncation}
    \begin{aligned}
      \norm{\mathcal LE_c-\mathcal L_{\near}^{c}(r)E_c}
      &\le\sum_{\operatorname{dist}(i,S_c)>R,\alpha}
          \norm{\mathcal L_{i\alpha}E_c}
        +\sum_{\operatorname{dist}(i,S_c)\le R,\alpha}
          \norm{(\mathcal L_{i\alpha}-\mathcal L_{i\alpha}^{(R)})E_c}\\
      &\le O(\beta(1+\beta))\bigl[S(1/(2\ell_\beta))e^{-R/(2\ell_\beta)}
        +(2R+1)^D e^{-R/\ell_\beta}\bigr]\\
      &\le O(\beta(1+\beta)^{D+1})(1+r)^D e^{-r/(4\ell_\beta)}.
    \end{aligned}
  \end{equation}
  In the last step we used $R=\lfloor r/2\rfloor$
  and~\eqref{eq:lattice-sum-bound} with $b=2$.

  \emph{Spatial off-diagonal decay of the Gram matrix.}
  Let $\ell=\operatorname{dist}(S_a,S_c)\ge8$ and $r=\lfloor\ell/4\rfloor$.
  To bound $K_{ac}=\langle\mathcal LE_a,\mathcal LE_c\rangle_G$, we want
  the maps centered near $S_a$ to act on an observable supported near
  $S_c$. We can then use~\eqref{eq:local-map-action} to exploit the
  distance between them.

  First, we replace $\mathcal LE_c$ by $\mathcal L_{\near}^{c}(r)E_c$,
  which is supported on $B(S_c,r)$. By Cauchy--Schwarz,
  $\norm{X}_G\le\norm{X}$ (Lemma~\ref{lem:weighted-norms}),
  and~\eqref{eq:gram-column-norm}--\eqref{eq:gram-column-truncation},
  \begin{equation*}
    \begin{aligned}
      \bigl|K_{ac}
        -\langle\mathcal LE_a,\mathcal L_{\near}^{c}(r)E_c\rangle_G\bigr|
      &\le\norm{\mathcal LE_a}
        \norm{\mathcal LE_c-\mathcal L_{\near}^{c}(r)E_c}\\
      &\le O(\beta(1+\beta)^{2D+3})(1+r)^D e^{-r/(4\ell_\beta)}.
    \end{aligned}
  \end{equation*}

  Next, we expand $\mathcal LE_a$ and discard the terms centered
  farther than $r$ from $S_a$. Applying the tail estimate used
  in~\eqref{eq:gram-column-truncation} with threshold $r$, we obtain
  \begin{equation*}
    \begin{aligned}
      &\sum_{\operatorname{dist}(i,S_a)>r,\alpha}
        |\langle\mathcal L_{i\alpha}E_a,\mathcal L_{\near}^{c}(r)E_c\rangle_G|\\
      &\qquad\le O(\beta(1+\beta)^{D+1})e^{-r/(2\ell_\beta)}
        \norm{\mathcal L_{\near}^{c}(r)E_c}.
    \end{aligned}
  \end{equation*}

  Finally, we move each remaining $\mathcal L_{i\alpha}$ to the right.
  This is why we truncated only the second argument to $B(S_c,r)$.
  The truncated map $\mathcal L_{\near}^{c}(r)$ need not be GNS
  self-adjoint, whereas
  every full map $\mathcal L_{i\alpha}$ is (Lemma~\ref{lem:gns-laplacian}).
  Thus
  \begin{equation*}
    \langle\mathcal L_{i\alpha}E_a,\mathcal L_{\near}^{c}(r)E_c\rangle_G
    =\langle E_a,\mathcal L_{i\alpha}\mathcal L_{\near}^{c}(r)E_c\rangle_G.
  \end{equation*}
  For $\operatorname{dist}(i,S_a)\le r$, the distance from $i$ to
  $B(S_c,r)$ is at least $\ell-2r$. Applying~\eqref{eq:local-map-action}
  and using $\norm{E_a}\le1$, we find
  \begin{equation*}
    |\langle E_a,\mathcal L_{i\alpha}\mathcal L_{\near}^{c}(r)E_c\rangle_G|
    \le O(\beta(1+\beta))e^{-(\ell-2r)/\ell_\beta}
    \norm{\mathcal L_{\near}^{c}(r)E_c}.
  \end{equation*}

  By the triangle inequality
  and~\eqref{eq:gram-column-norm}--\eqref{eq:gram-column-truncation},
  \begin{equation*}
    \norm{\mathcal L_{\near}^{c}(r)E_c}
    \le O((1+\beta)^{D+2})\bigl[1+(1+r)^D e^{-r/(4\ell_\beta)}\bigr].
  \end{equation*}
  The remaining terms in the expansion of $\mathcal LE_a$ are indexed by
  $i\in B(S_a,r)$ and $\alpha=0,\ldots,d^2-1$.
  Since $|B(S_a,r)|\le\kappa(2r+1)^D$, there are at most
  $d^2\kappa(2r+1)^D$ such terms.
  Summing the individual bounds and using the norm estimate above, we find
  \begin{equation*}
    \sum_{i\in B(S_a,r),\alpha}
    |\langle E_a,\mathcal L_{i\alpha}\mathcal L_{\near}^{c}(r)E_c\rangle_G|
    \le O(\beta(1+\beta)^{D+3})(1+r)^{2D}e^{-(\ell-2r)/\ell_\beta}.
  \end{equation*}
  By the triangle inequality and the estimates above,
  \begin{equation}\label{eq:gram-entry-decay}
    \begin{aligned}
      |K_{ac}|
      &\le \bigl|K_{ac}
        -\langle\mathcal LE_a,\mathcal L_{\near}^{c}(r)E_c\rangle_G\bigr|\\
      &\quad +\Biggl|\langle\mathcal LE_a,
        \mathcal L_{\near}^{c}(r)E_c\rangle_G
        -\sum_{i\in B(S_a,r),\alpha}
        \langle\mathcal L_{i\alpha}E_a,
        \mathcal L_{\near}^{c}(r)E_c\rangle_G\Biggr|\\
      &\quad +\sum_{i\in B(S_a,r),\alpha}\bigl|
        \langle\mathcal L_{i\alpha}E_a,
        \mathcal L_{\near}^{c}(r)E_c\rangle_G\bigr|\\
      &\le O(\beta(1+\beta)^{2D+3})(1+\ell)^{2D}e^{-\ell/(16\ell_\beta)}\\
      &\le O((1+\beta)^{4D+4})e^{-\ell/(32\ell_\beta)}.
    \end{aligned}
  \end{equation}
  Here we used $\ell/4-1\le r\le\ell/4$. In the last step, we absorbed
  the polynomial factor into half of the exponential decay using
  $\sup_{x\ge0}(1+x)^{2D}e^{-x/(32\ell_\beta)}
  =O(\ell_\beta^{2D})=O((1+\beta)^{2D})$.
  Indeed, substituting $u=x/\ell_\beta$ and using $\ell_\beta\ge1$
  bounds the supremum by
  $\ell_\beta^{2D}\sup_{u\ge0}(1+u)^{2D}e^{-u/32}$.
  For $\ell<8$,~\eqref{eq:gram-column-norm} implies the final bound
  directly.

  \emph{Summing the Gram entries.}
  For fixed $a$, we bound the largest exponential over pairs of sites
  in $S_a\times S_c$ by their sum.
  Using~\eqref{eq:gram-entry-decay}, we obtain
  \begin{equation}\label{eq:gram-row-sum}
    \begin{aligned}
      \sum_c|K_{ac}|
      &\le O((1+\beta)^{4D+4})\sum_c
        e^{-\operatorname{dist}(S_a,S_c)/(32\ell_\beta)}\\
      &\le O((1+\beta)^{4D+4})\sum_c\sum_{x\in S_a}\sum_{y\in S_c}
        e^{-\operatorname{dist}(x,y)/(32\ell_\beta)}\\
      &= O((1+\beta)^{4D+4})\sum_{x\in S_a}\sum_{y\in\Lambda}
        \#\{c:y\in S_c\}\,e^{-\operatorname{dist}(x,y)/(32\ell_\beta)}\\
      &\le O((1+\beta)^{4D+4})\,q\,|S_a|\,S(1/(32\ell_\beta))\\
      &\le O((1+\beta)^{5D+4}).
    \end{aligned}
  \end{equation}
  This bound is uniform in $a$ since each site belongs to at most $q$
  supports, $|S_a|\le\kappa$, and~\eqref{eq:lattice-sum-bound} with $b=32$
  gives $S(1/(32\ell_\beta))=O((1+\beta)^D)$.
  Since $K$ is Hermitian, its column sums satisfy the same bound.
  Lemma~\ref{lem:schur} yields $\norm{K}\le O((1+\beta)^{5D+4})$.
  The identity~\eqref{eq:gram-quadratic-form} now
  proves~\eqref{eq:gram-operator-bound}.
\end{proof}

\subsection{Coercivity of the Laplacian}\label{sec:coercivity}
We now establish the coercivity bound
\begin{equation*}
  \langle W,\mathcal LW\rangle_G
  =\sum_{i,\alpha}\norm{[F_{i\alpha},W]}_G^2
  \ge e^{-O(1+\beta)}\norm{v}_2^2.
\end{equation*}
The key step is to relate the filtered gradients to the raw gradients,
whose collective sensitivity to the interaction coefficients was
established in Section~\ref{sec:gradient-interpolation}.

The following lemma refines the local-faithfulness estimate of Chen,
Anshu, and Nguyen~\cite[Lemma~III.6]{CAN} via a frequency cutoff
independent of temperature.
Related fixed-bandwidth KMS estimates appear
in~\cite[Section~3.2]{Yang26}.
At infinite temperature, the squared KMS norm of $A$ is simply
$d^{-n}\operatorname{Tr}(A^\dagger A)$.
Hence, the lemma shows that, for operators of fixed support size, the KMS
norm can decrease at most exponentially in the inverse temperature
$\beta$, uniformly in the system size.
We defer its proof to Section~\ref{sec:local-kms-proof} and first use it
to establish coercivity.

\begin{lemma}[Local KMS lower bound]%
  \label{lem:kms}
  In the local Hamiltonian model of Section~\ref{sec:model}, let $s$ be a
  positive integer and let $A$ be supported on $S\subset\Lambda$ with
  $|S|\le s$.
  Then
  \begin{equation}\label{eq:local-kms-comparison}
    \norm{A}_K^2\ge \frac{1}{8d^{2s}}\,e^{-\beta(\Omega+1)}
    d^{-n}\operatorname{Tr}(A^\dagger A),
  \end{equation}
  where the frequency cutoff $\Omega$ depends only on $s$ and the
  local parameters and is specified in Section~\ref{sec:local-kms-proof}.
\end{lemma}
We now quantify how the single-site commutators detect all coefficient
directions.
\begin{lemma}[Complete on-site tests]\label{lem:onsite-counting}
  For every traceless Hermitian $W$,
  \begin{equation}\label{eq:coefficient-sum-lower-bound}
    \sum_{i,\alpha}\operatorname{Tr}({[P_{i\alpha},W]}^\dagger[P_{i\alpha},W])
    \ge2d^2\operatorname{Tr}(W^2).
  \end{equation}
  For $W=\sum_a v_a E_a$, the right-hand side is at least
  $2c_0d^{n+2}\norm{v}_2^2$ by~\eqref{eq:interaction-normalization}.
\end{lemma}
\begin{proof}
  This is the complete-basis version of the Pauli coefficient test
  in~\cite[proof of Lemma~III.7]{CAN}.
  Fix a site $i$ and recall that the projection $Q_i$ is defined by
  $Q_i(A)=A-(I_i/d)\otimes\operatorname{Tr}_i(A)$, where
  $\operatorname{Tr}_i$ denotes the unnormalized partial trace over
  site $i$.
  Write $P_\alpha$ for the $d\times d$ matrix by which $P_{i\alpha}$ acts
  on site $i$.
  Orthonormality for the normalized trace means that the matrices
  $P_\alpha/\sqrt d$ form an orthonormal basis of $\mathbb C^{d\times d}$
  for the Hilbert--Schmidt inner product.

  Expanding the matrix units in this basis gives the completeness relation
  $\sum_\alpha{(P_\alpha)}_{jk}\overline{{(P_\alpha)}_{ml}}
  =d\,\delta_{jm}\delta_{kl}$.
  Write an arbitrary operator $A$ on the full lattice in blocks with
  respect to site $i$,
  \begin{equation*}
    A=\sum_{k,l=1}^d |k\rangle\langle l|_i\otimes A_{kl},
    \qquad \operatorname{Tr}_i(A)=\sum_{k=1}^d A_{kk},
  \end{equation*}
  where each $A_{kl}$ acts on the remaining sites.
  Since $P_\alpha$ is Hermitian, $(P_\alpha)_{lm}=\overline{(P_\alpha)_{ml}}$.
  Applying the completeness relation to the $(j,m)$ block, we obtain
  \begin{equation*}
    \begin{aligned}
      \Bigl(\sum_\alpha P_{i\alpha}AP_{i\alpha}\Bigr)_{jm}
      &=\sum_{k,l} A_{kl}\sum_\alpha (P_\alpha)_{jk}
        \overline{(P_\alpha)_{ml}}\\
      &=d\,\delta_{jm}\sum_k A_{kk}
       =d\,\delta_{jm}\operatorname{Tr}_i(A).
    \end{aligned}
  \end{equation*}
  Thus
  \begin{equation}\label{eq:onsite-partial-trace}
    \sum_\alpha P_{i\alpha}AP_{i\alpha}
    =dI_i\otimes\operatorname{Tr}_i(A).
  \end{equation}
  Taking $A=I$ in~\eqref{eq:onsite-partial-trace} gives
  $\sum_\alpha P_{i\alpha}^2=d^2I$.
  Expanding the double commutators and
  applying~\eqref{eq:onsite-partial-trace} with $A=W$, we obtain
  \begin{equation*}
    \sum_\alpha(\delta^{\raw}_{i\alpha})^2(W)
    =2d^2W-2dI_i\otimes\operatorname{Tr}_i(W)
    =2d^2Q_i(W).
  \end{equation*}
  We take the Hilbert--Schmidt inner product of both sides with $W$.
  On the left, we use the self-adjointness of $\delta^{\raw}_{i\alpha}$
  to obtain
  \begin{equation*}
    \sum_\alpha\langle W,(\delta^{\raw}_{i\alpha})^2(W)\rangle_{\HS}
    =\sum_\alpha\operatorname{Tr}\bigl(
      [P_{i\alpha},W]^\dagger[P_{i\alpha},W]\bigr).
  \end{equation*}
  On the right, $Q_i$ is an orthogonal projection, so it is self-adjoint
  and satisfies $Q_i^2=Q_i$. Since $Q_i(W)$ is Hermitian, we have
  \begin{equation*}
    2d^2\langle W,Q_i(W)\rangle_{\HS}
    =2d^2\langle Q_i(W),Q_i(W)\rangle_{\HS}
    =2d^2\operatorname{Tr}\bigl(Q_i(W)^2\bigr).
  \end{equation*}
  Equating the two sides, we obtain
  \begin{equation}\label{eq:on-site-commutator-identity}
    \sum_\alpha\operatorname{Tr}\bigl(
      [P_{i\alpha},W]^\dagger[P_{i\alpha},W]\bigr)
    =2d^2\operatorname{Tr}\bigl(Q_i(W)^2\bigr).
  \end{equation}
  The $Q_i$ are commuting Hilbert--Schmidt orthogonal projections.
  In a tensor-product basis, every nonscalar component is counted at
  least once by $\sum_i Q_i$.
  Since $W$ is traceless, summing
  gives~\eqref{eq:coefficient-sum-lower-bound}.
\end{proof}

We now transfer the KMS lower bound in Lemma~\ref{lem:kms} for the raw
gradients $[P_{i\alpha},W]$ to a GNS lower bound for the filtered
gradients $[F_{i\alpha},W]$.
The key observation is that, for Hermitian $W$, the raw gradient is
precisely the anti-Hermitian part of the filtered gradient, which opens
the way to the following coercivity bound.
\begin{proposition}[Coercivity of the filtered Laplacian]%
  \label{prop:energy}
  For $W=\sum_a v_a E_a$ with $v\in\mathbb R^m$,
  \begin{equation}\label{eq:gradient-energy-lower-bound}
    \langle W,\mathcal LW\rangle_G
    =\sum_{i,\alpha}\norm{[F_{i\alpha},W]}_G^2
    \ge e^{-O(1+\beta)}\norm{v}_2^2.
  \end{equation}
\end{proposition}
\begin{proof}
  \emph{Relating the raw and filtered gradients.}
  Fix $i,\alpha$. We first bound the GNS norm of the filtered gradient
  $[F_{i\alpha},W]$ from below in terms of the raw gradient $[P_{i\alpha},W]$.
  Since $W$ is Hermitian and $F_{i\alpha}+F_{i\alpha}^\dagger=2P_{i\alpha}$,
  \begin{equation*}
    \frac{[F_{i\alpha},W]-[F_{i\alpha},W]^\dagger}{2}
    =\Bigl[\frac{F_{i\alpha}+F_{i\alpha}^\dagger}{2},W\Bigr]
    =[P_{i\alpha},W].
  \end{equation*}
  To isolate this anti-Hermitian part, we use the symmetric KMS inner
  product. For any Hermitian $R$, cyclicity of the trace and
  $[P_{i\alpha},W]^\dagger=-[P_{i\alpha},W]$ imply
  $\overline{\langle[P_{i\alpha},W],R\rangle_K}
  =-\langle[P_{i\alpha},W],R\rangle_K$.
  Thus the Hermitian part of $[F_{i\alpha},W]$ contributes nothing
  to the real part of the following KMS inner product, i.e.
  \begin{equation*}
    \operatorname{Re}\langle[P_{i\alpha},W],[F_{i\alpha},W]\rangle_K
    =\norm{[P_{i\alpha},W]}_K^2.
  \end{equation*}

  To recover the GNS norm of the filtered gradient, we use cyclicity
  of the trace and apply Cauchy--Schwarz in the Hilbert--Schmidt inner product:
  \begin{equation*}
    \begin{aligned}
      \norm{[P_{i\alpha},W]}_K^2
      &\le \bigl|\langle[P_{i\alpha},W],[F_{i\alpha},W]\rangle_K\bigr|\\
      &= \bigl|\langle\sqrt\rho\,[P_{i\alpha},W],
        [F_{i\alpha},W]\sqrt\rho\rangle_{\HS}\bigr|\\
      &\le \norm{\sqrt\rho\,[P_{i\alpha},W]}_F
        \norm{[F_{i\alpha},W]\sqrt\rho}_F\\
      &=\norm{[P_{i\alpha},W]}_G\norm{[F_{i\alpha},W]}_G.
    \end{aligned}
  \end{equation*}
  In the last equality we used anti-Hermiticity to write
  $\norm{\sqrt\rho\,[P_{i\alpha},W]}_F
  =\norm{[P_{i\alpha},W]\sqrt\rho}_F$.
  Since $\rho$ is faithful, for $[P_{i\alpha},W]\ne0$ we obtain
  \begin{equation}\label{eq:direct-pairing}
    \norm{[F_{i\alpha},W]}_G^2
    \ge\frac{\norm{[P_{i\alpha},W]}_K^4}{\norm{[P_{i\alpha},W]}_G^2}.
  \end{equation}

  \emph{Local norm estimates.}
  Both norms on the right of~\eqref{eq:direct-pairing} involve only
  the raw gradient. Since only terms with $i\in S_a$ contribute to
  $[P_{i\alpha},W]$, its support $S$ contains at most $s=1+q(\kappa-1)$ sites.
  To bound the denominator, write
  $[P_{i\alpha},W]=[P_{i\alpha},W]_S\otimes I_{S^c}$, where
  $[P_{i\alpha},W]_S$ denotes the restriction of the commutator to $S$.
  Tensoring with $I_{S^c}$ preserves the operator norm and multiplies
  the squared Frobenius norm by $d^{n-|S|}$. Thus
  \begin{equation*}
    \begin{aligned}
      \norm{[P_{i\alpha},W]}_G^2
      &\le\norm{[P_{i\alpha},W]}^2
       =\norm{[P_{i\alpha},W]_S}^2
       \le\norm{[P_{i\alpha},W]_S}_F^2\\
      &=d^{|S|-n}\norm{[P_{i\alpha},W]}_F^2
       \le d^{s-n}\norm{[P_{i\alpha},W]}_F^2.
    \end{aligned}
  \end{equation*}
  For the numerator, we square the lower bound in Lemma~\ref{lem:kms}
  to obtain
  \begin{equation*}
    \norm{[P_{i\alpha},W]}_K^4\ge e^{-O(1+\beta)}
    \bigl(d^{-n}\norm{[P_{i\alpha},W]}_F^2\bigr)^2.
  \end{equation*}
  Substituting into~\eqref{eq:direct-pairing} and cancelling one factor of
  $d^{-n}\norm{[P_{i\alpha},W]}_F^2$, we find
  \begin{equation}\label{eq:filtered-commutator-comparison}
    \norm{[F_{i\alpha},W]}_G^2
    \ge \frac{e^{-O(1+\beta)}}{d^s}\,
      d^{-n}\operatorname{Tr}\bigl([P_{i\alpha},W]^\dagger[P_{i\alpha},W]\bigr).
  \end{equation}
  This also holds when $[P_{i\alpha},W]=0$, since the right-hand side then
  vanishes.

  \emph{Summing over gradients.}
  The bound in~\eqref{eq:filtered-commutator-comparison} is uniform in
  $i,\alpha$. Summing and applying Lemma~\ref{lem:onsite-counting}, we obtain
  \begin{equation*}
    \begin{aligned}
      \langle W,\mathcal LW\rangle_G
      &=\sum_{i,\alpha}\norm{[F_{i\alpha},W]}_G^2\\
      &\ge \frac{e^{-O(1+\beta)}}{d^s}\,2d^2 d^{-n}\operatorname{Tr}(W^2)\\
      &\ge 2c_0d^{2-s}e^{-O(1+\beta)}\norm{v}_2^2,
    \end{aligned}
  \end{equation*}
  where the last step uses~\eqref{eq:interaction-normalization}.
  Since $s$ depends only on the local parameters, this
  proves~\eqref{eq:gradient-energy-lower-bound}.
\end{proof}

\subsection{Proof of the local KMS comparison}\label{sec:local-kms-proof}
We prove Lemma~\ref{lem:kms} by approximating local unitaries with
operators whose matrix entries vanish whenever the two energies differ
by more than a fixed threshold.
The approximation error is small in operator norm, while conjugation by
$e^{\beta H/4}$ enlarges the approximants by at most $e^{O(\beta)}$.
We first establish the two estimates needed for this construction.

\begin{lemma}[Local commutator bounds]\label{lem:local-commutators}
  Let $A$ be supported on $S\subset\Lambda$ with $|S|\le s$.
  For every integer $j\ge0$,
  \begin{equation}\label{eq:nested-commutator}
    \norm{\operatorname{ad}_H^j A}
    \le\prod_{h=0}^{j-1}2g(s+h\kappa)\norm{A}
    \le [2g(s+\kappa)]^j j!\norm{A}.
  \end{equation}
  Moreover, for $0<u\le1/(4g(s+\kappa))$,
  \begin{equation}\label{eq:short-imaginary-time}
    \norm{e^{\pm u\operatorname{ad}_H}A}\le2\norm{A}.
  \end{equation}
\end{lemma}
\begin{proof}
  This is the nested-commutator estimate of Kuwahara, Mori, and
  Saito~\cite[Appendix~B, Lemma~3]{KMS16} in our notation; we include the
  support-counting argument.
  For an interaction sequence $(b_1,\ldots,b_j)$, put
  $X_r=S\cup S_{b_1}\cup\cdots\cup S_{b_r}$, with $X_0=S$.
  A term in the commutator expansion can be nonzero only if
  $S_{b_r}\cap X_{r-1}\ne\varnothing$ at every step.
  Hence
  \begin{equation*}
    \operatorname{ad}_H^j A
    =\sum_{\substack{b_1,\ldots,b_j:\\
      S_{b_r}\cap X_{r-1}\ne\varnothing\ (1\le r\le j)}}
      \mu_{b_1}\cdots\mu_{b_j}
      [E_{b_j},[E_{b_{j-1}},\ldots,[E_{b_1},A]\ldots]].
  \end{equation*}
  Each nested commutator has norm at most $2^j\norm{A}$, and
  $|X_{r-1}|\le s+(r-1)\kappa$.
  For each fixed prefix,
  \begin{equation*}
    \sum_{b_r:S_{b_r}\cap X_{r-1}\ne\varnothing}|\mu_{b_r}|
    \le\sum_{i\in X_{r-1}}\sum_{b:i\in S_b}|\mu_b|
    \le g\bigl(s+(r-1)\kappa\bigr).
  \end{equation*}
  Summing from the last index to the first and combining this bound with
  $s+h\kappa\le(s+\kappa)(h+1)$ proves~\eqref{eq:nested-commutator}.
  Finally, the exponential series gives
  \begin{equation*}
    \norm{e^{\pm u\operatorname{ad}_H}A}
    \le\sum_{j\ge0}\frac{u^j}{j!}\norm{\operatorname{ad}_H^j A}
    \le\sum_{j\ge0}[2ug(s+\kappa)]^j\norm{A}\le2\norm{A},
  \end{equation*}
  which is~\eqref{eq:short-imaginary-time}.
\end{proof}

We next choose a compact frequency window with a continuously
differentiable transition.
The polynomial $p(t)=1-3t^2+2t^3$ is the standard cubic Hermite
interpolant~\cite[Chapter~IV, pp.~39--40]{deBoor01}, namely the unique
polynomial of degree at most three with $p(0)=1$, $p(1)=0$, and
$p'(0)=p'(1)=0$.
For $\Omega\ge1$, define
\begin{equation}\label{eq:cutoff-definition}
  w_\Omega(x)=
  \begin{cases}
    1,& |x|\le\Omega,\\
    p(|x|-\Omega),&\Omega<|x|<\Omega+1,\\
    0,&|x|\ge\Omega+1.
  \end{cases}
\end{equation}
By~\eqref{eq:multiplier-definition}, the $(j,k)$ matrix entry of
$w_\Omega(\operatorname{ad}_H)A$ is
$w_\Omega(\varepsilon_j-\varepsilon_k)A_{jk}$.
Thus this map preserves energy differences at most $\Omega$, removes
those at least $\Omega+1$, and smoothly attenuates the intermediate ones.
It is a frequency cutoff for the real-time evolution
$e^{itH}Ae^{-itH}$.
The next lemma bounds the discarded part and the imaginary-time growth of
a band-limited operator.
For a local observable, entries far from the diagonal in the energy
eigenbasis have a small collective contribution, so removing large energy
differences changes the operator by an exponentially small amount in
operator norm.
Once these off-diagonal entries have been removed, conjugation by the
Gibbs state is controlled by the preserved energy bandwidth, independently
of the volume.
The second assertion applies to any operator with this bandwidth, whether
or not it was obtained from a local observable.

\begin{lemma}[Fixed frequency cutoff]\label{lem:cutoff}
  Let $w_\Omega$ be defined by~\eqref{eq:cutoff-definition}, with
  $\Omega\ge1$.
  \begin{itemize}
    \item \emph{Frequency truncation error.}
    For $A$ supported on at most $s$ sites and
    $0<u\le1/(4g(s+\kappa))$,
    \begin{equation}\label{eq:frequency-cutoff-error}
      \norm{A-w_\Omega(\operatorname{ad}_H)A}
      \le\frac{2\sqrt{1+(u+3/2)^2}}{\sqrt u}\,e^{-u\Omega}\norm{A}.
    \end{equation}
    \item \emph{Imaginary-time conjugation bound.}
    Let $A$ satisfy $A_{jk}=0$ whenever $|\varepsilon_j-\varepsilon_k|>\Omega$.
    For every real $t$,
    \begin{equation}\label{eq:cutoff-conjugation}
      \norm{\rho^t A\rho^{-t}}
      \le e^{\beta|t|\Omega}\norm{A}.
    \end{equation}
  \end{itemize}
\end{lemma}
\begin{proof}
  For the frequency truncation error, we separate the positive and negative
  frequency contributions and write
  \begin{equation*}
    A-w_\Omega(\operatorname{ad}_H)A
    =h_+(\operatorname{ad}_H)e^{u\operatorname{ad}_H}A
      +h_-(\operatorname{ad}_H)e^{-u\operatorname{ad}_H}A,
  \end{equation*}
  where
  \begin{equation*}
    h_+(x)=\mathbf1_{x\ge0}(1-w_\Omega(x))e^{-ux},
    \qquad h_-(x)=h_+(-x).
  \end{equation*}
  This decomposition follows from the identity
  $1-w_\Omega(x)=h_+(x)e^{ux}+h_-(x)e^{-ux}$.

  The advantage of this decomposition is that
  Lemma~\ref{lem:local-commutators} already ensures
  \begin{equation*}
    \norm{e^{\pm u\operatorname{ad}_H}A}\le2\norm{A},
  \end{equation*}
  while the remaining multipliers $h_\pm$ vanish for $|x|\le\Omega$
  and decay exponentially as $|x|\to\infty$.
  By Lemma~\ref{lem:operator-fourier}, it therefore suffices to bound
  their $H^1(\mathbb R)$ norms.

  Since $p'(t)=-6t(1-t)$ and $t(1-t)\le1/4$ for $t\in[0,1]$,
  we have $|w_\Omega'(x)|\le3/2$ for every $x\in\mathbb R$.
  Thus $h_\pm$ are continuously differentiable and satisfy
  \begin{equation*}
    |h_\pm(x)|\le e^{-u|x|},
    \qquad |h_\pm'(x)|\le(u+3/2)e^{-u|x|}.
  \end{equation*}
  Integrating over $\rinterval{\Omega}{\infty}$ for $h_+$ and
  $\linterval{-\infty}{-\Omega}$ for $h_-$, we obtain
  \begin{equation*}
    \norm{h_\pm}_{H^1}^2
    =\norm{h_\pm}_{L^2}^2+\norm{h_\pm'}_{L^2}^2
    \le\frac{1+(u+3/2)^2}{2u}e^{-2u\Omega}.
  \end{equation*}
  Combining Lemmas~\ref{lem:operator-fourier} and~\ref{lem:local-commutators},
  we complete the proof of~\eqref{eq:frequency-cutoff-error} by
  \begin{equation*}
    \begin{aligned}
      \norm{A-w_\Omega(\operatorname{ad}_H)A}
      &\le \sum_{\pm}\frac{1}{\sqrt2}\norm{h_\pm}_{H^1}
        \norm{e^{\pm u\operatorname{ad}_H}A}\\
      &\le\frac{2\sqrt{1+(u+3/2)^2}}{\sqrt u}\,e^{-u\Omega}\norm{A}.
    \end{aligned}
  \end{equation*}

  For the imaginary-time conjugation bound, we use
  $\rho^t A\rho^{-t}=e^{-\beta t\operatorname{ad}_H}A$ and expand
  the exponential
  \begin{equation*}
    \norm{\rho^t A\rho^{-t}}
    \le\sum_{\ell=0}^\infty\frac{(\beta|t|)^\ell}{\ell!}
      \norm{\operatorname{ad}_H^\ell A}.
  \end{equation*}
  It therefore suffices to show that
  $\norm{\operatorname{ad}_H^\ell A}\le\Omega^\ell\norm{A}$
  for every integer $\ell\ge0$.

  The bandwidth assumption implies that for every integer $\ell\ge0$,
  \begin{equation*}
    \norm{\operatorname{ad}_H^\ell A}
    \le\norm{\operatorname{ad}_H^\ell A}_F
    \le\Omega^\ell\norm{A}_F.
  \end{equation*}
  In particular,
  \begin{equation*}
    \sup_{\ell\ge0}\Omega^{-\ell}\norm{(i\operatorname{ad}_H)^\ell A}
    \le\norm{A}_F<\infty.
  \end{equation*}
  Since $i\operatorname{ad}_H$ generates the one-parameter group
  of isometries $B\mapsto e^{irH}Be^{-irH}$ in the operator norm,
  we can apply Pesenson's Bernstein-vector lemma~\cite[Lemma~2.4]{Pesenson15}
  to obtain
  \begin{equation*}
    \norm{\operatorname{ad}_H^\ell A}\le\Omega^\ell\norm{A}
    \qquad\text{for every integer }\ell\ge0.
  \end{equation*}
  Substituting this bound into the series, we obtain
  \begin{equation*}
    \norm{\rho^t A\rho^{-t}}
    \le\sum_{\ell=0}^\infty\frac{(\beta|t|\Omega)^\ell}{\ell!}\norm{A}
    =e^{\beta|t|\Omega}\norm{A}.
  \end{equation*}
\end{proof}

\begin{remark}\label{rem:cutoff-unitary}
  For a unitary $U$ supported on at most $s$ sites and a fixed tolerance
  $\epsilon>0$,~\eqref{eq:frequency-cutoff-error} allows us to choose
  $\Omega$ independently of $\beta$ and the volume so that
  $\norm{U-w_\Omega(\operatorname{ad}_H)U}\le\epsilon$.
  The approximant $U_\Omega=w_\Omega(\operatorname{ad}_H)U$ has energy
  bandwidth $\Omega+1$ and norm at most $1+\epsilon$.
  Taking $t=-1/4$ in~\eqref{eq:cutoff-conjugation}, with bandwidth
  $\Omega+1$, gives
  \begin{equation*}
    \norm{\rho^{-1/4}U_\Omega\rho^{1/4}}
    \le(1+\epsilon)e^{\beta(\Omega+1)/4}.
  \end{equation*}
  For fixed $s$ and $\epsilon$, this is at most $e^{O(1+\beta)}$.
\end{remark}

Following the approach of~\cite{CAN}, we use local unitaries
to rotate $A$ into a direction where its KMS norm admits a
uniform lower bound depending only on the support size.
The key observation is that these local rotations can scale
the KMS norm by only a controlled factor, since
Lemma~\ref{lem:cutoff} allows us to approximate them in bounded energy
bandwidth.
\begin{proof}[Proof of Lemma~\ref{lem:kms}]
  The case $A=0$ is immediate.
  By homogeneity, assume $d^{-n}\operatorname{Tr}(A^\dagger A)=1$; then
  $\operatorname{Tr}_S(A^\dagger A)=d^{|S|}$ and $\norm{A}\le d^{s/2}$.
  We first relate $\norm{A}_K$ to $\norm{U^\dagger AV}_K$ for arbitrary local
  unitaries, and then use Haar averaging to choose a pair for which the
  latter norm has a uniform lower bound.

  \emph{Step 1. KMS lower bound from frequency-truncated rotations.}
  We improve the constant dependence in~\cite[Eq.~(3.6)]{CAN} using the
  Fourier analysis in Lemma~\ref{lem:cutoff}.
  Let $U,V$ be arbitrary unitaries supported on $S$, extended by the
  identity on $S^c$.
  Set $u=1/(4g(s+\kappa))$ and $\epsilon={(6d^{3s/2})}^{-1}$.
  Choose the cutoff width
  $\Omega=\max\{1,u^{-1}\log(2\sqrt{1+(u+3/2)^2}/(\epsilon\sqrt u))\}$.
  These choices depend only on $s$ and the fixed local parameters.

  Applying Remark~\ref{rem:cutoff-unitary} to both $U$ and $V$,
  we obtain approximants $U_\Omega$ and $V_\Omega$ satisfying
  \begin{equation*}
    \norm{U-U_\Omega},\norm{V-V_\Omega}\le\epsilon,
    \qquad
    \norm{U_\Omega},\norm{V_\Omega}\le1+\epsilon,
  \end{equation*}
  and
  \begin{equation*}
    \norm{\rho^{-1/4}U_\Omega\rho^{1/4}},
    \norm{\rho^{-1/4}V_\Omega\rho^{1/4}}
    \le(1+\epsilon)e^{\beta(\Omega+1)/4}.
  \end{equation*}
  The exact factorization
  \begin{equation*}
    \rho^{1/4}U_\Omega^\dagger AV_\Omega\rho^{1/4}
    ={(\rho^{-1/4}U_\Omega\rho^{1/4})}^\dagger
      (\rho^{1/4}A\rho^{1/4})
      (\rho^{-1/4}V_\Omega\rho^{1/4})
  \end{equation*}
  allows us to estimate the two outer factors in operator norm and the
  middle factor in Frobenius norm.
  Indeed, for any $X,Y,Z$,
  \begin{equation*}
    \begin{aligned}
      \norm{XYZ}_F^2
      &=\operatorname{Tr}(Z^\dagger Y^\dagger X^\dagger XYZ)
      \le\norm{X}^2\operatorname{Tr}(Y^\dagger YZZ^\dagger)\\
      &\le\norm{X}^2\norm{Z}^2\norm{Y}_F^2.
    \end{aligned}
  \end{equation*}
  Since $\norm{B}_K=\norm{\rho^{1/4}B\rho^{1/4}}_F$, it follows that
  \begin{equation*}
    \norm{U_\Omega^\dagger AV_\Omega}_K
    \le\norm{\rho^{-1/4}U_\Omega\rho^{1/4}}
      \norm{\rho^{-1/4}V_\Omega\rho^{1/4}}\norm{A}_K
    \le{(1+\epsilon)}^2e^{\beta(\Omega+1)/2}\norm{A}_K.
  \end{equation*}
  Thus the KMS norm of the truncated product gives a lower bound on
  $\norm{A}_K$.

  To compare this product with $U^\dagger AV$,
  use~\eqref{eq:frequency-cutoff-error} to obtain
  $\norm{U-U_\Omega},\norm{V-V_\Omega}\le\epsilon$ and
  $\norm{U_\Omega}\le1+\epsilon$.
  The identity
  \begin{equation*}
    U^\dagger AV-U_\Omega^\dagger AV_\Omega
    ={(U-U_\Omega)}^\dagger AV+U_\Omega^\dagger A(V-V_\Omega)
  \end{equation*}
  and $\norm{B}_K\le\norm{B}$ imply
  \begin{equation}\label{eq:kms-cutoff-error}
    \norm{U^\dagger AV-U_\Omega^\dagger AV_\Omega}_K
    \le\epsilon(2+\epsilon)\norm{A}
    \le3\epsilon d^{s/2}=\frac{1}{2d^s}.
  \end{equation}
  Combining the two estimates via the triangle inequality gives, for
  every such pair $U,V$,
  \begin{equation}\label{eq:kms-unitary-reduction}
    \norm{A}_K\ge\frac{e^{-\beta(\Omega+1)/2}}{{(1+\epsilon)}^2}
    \left(\norm{U^\dagger AV}_K-\frac{1}{2d^s}\right).
  \end{equation}

  \emph{Step 2. Choosing appropriate unitaries by Haar averaging.}
  Following~\cite[Eq.~(3.5)]{CAN}, let $U,V$ be independent Haar-random
  unitaries supported on $S$ (extended by $I_{S^c}$).
  Since
  $\mathbb E_U[UXU^\dagger]=d^{-|S|}I_S\otimes\operatorname{Tr}_S(X)$
  (with tensor factors in their original order), averaging first over $U$
  and then over $V$, and using $\operatorname{Tr}_S(A^\dagger A)=d^{|S|}$,
  gives
  \begin{equation*}
    \begin{aligned}
      \mathbb E_{U,V}\norm{U^\dagger AV}_K^2
      &=\mathbb E_{U,V}\operatorname{Tr}(
        V\sqrt\rho V^\dagger A^\dagger U\sqrt\rho U^\dagger A)\\
      &=\mathbb E_V\operatorname{Tr}\!\left(V\sqrt\rho V^\dagger
        \bigl(d^{-|S|}A^\dagger A
          \otimes\operatorname{Tr}_S(\sqrt\rho)\bigr)\right)\\
      &=d^{-2|S|}\operatorname{Tr}_S(A^\dagger A)\,
        \operatorname{Tr}_{S^c}\!\bigl(
          {(\operatorname{Tr}_S\sqrt\rho)}^2\bigr)\\
      &=d^{-|S|}\operatorname{Tr}_{S^c}\!\bigl(
        {(\operatorname{Tr}_S\sqrt\rho)}^2\bigr).
    \end{aligned}
  \end{equation*}
  Let ${\{W_\gamma\}}_{\gamma=0}^{d^{2|S|}-1}$ be a unitary basis on $S$
  orthonormal for the normalized trace $d^{-|S|}\operatorname{Tr}_S$
  (e.g., the discrete Weyl unitaries), with $W_0=I_S$.
  Averaging over this basis implements the completely depolarizing channel
  on $S$, so
  \begin{equation*}
    I_S\otimes\operatorname{Tr}_S(\sqrt\rho)
    =d^{-|S|}\sum_\gamma(W_\gamma\otimes I_{S^c})\sqrt\rho
      (W_\gamma^\dagger\otimes I_{S^c})
    \succeq d^{-|S|}\sqrt\rho,
  \end{equation*}
  because every term is positive semidefinite and the $\gamma=0$ term is
  $\sqrt\rho$.
  Multiplying by $\sqrt\rho\succeq0$ and taking the trace yields
  \begin{equation*}
    \begin{aligned}
      \operatorname{Tr}_{S^c}\bigl({(\operatorname{Tr}_S\sqrt\rho)}^2\bigr)
      &=\operatorname{Tr}\bigl(
        \sqrt\rho(I_S\otimes\operatorname{Tr}_S\sqrt\rho)\bigr)\\
      &\ge d^{-|S|}\operatorname{Tr}(\rho)
      =d^{-|S|}.
    \end{aligned}
  \end{equation*}
  Thus $\mathbb E_{U,V}\norm{U^\dagger AV}_K^2\ge d^{-2|S|}\ge d^{-2s}$, so
  there exists a pair $U,V$ supported on $S$ satisfying
  \begin{equation}\label{eq:haar-witness}
    \norm{U^\dagger AV}_K\ge d^{-s}.
  \end{equation}
  Substituting this pair into~\eqref{eq:kms-unitary-reduction} yields
  $\norm{A}_K\ge e^{-\beta(\Omega+1)/2}/(2d^s{(1+\epsilon)}^2)$.
  Squaring and restoring the normalization of $A$ yields
  \begin{equation*}
    \norm{A}_K^2
    \ge\frac{e^{-\beta(\Omega+1)}}{4d^{2s}{(1+\epsilon)}^4}
      d^{-n}\operatorname{Tr}(A^\dagger A).
  \end{equation*}
  Since $4(1+\epsilon)^4\le4(7/6)^4<8$, this gives
  \begin{equation}\label{eq:explicit-local-kms}
    \norm{A}_K^2\ge\frac{1}{8d^{2s}}\,e^{-\beta(\Omega+1)}
      d^{-n}\operatorname{Tr}(A^\dagger A),
  \end{equation}
  proving~\eqref{eq:local-kms-comparison}.
\end{proof}

\subsection{Completion of the proof}\label{sec:proof-completion}
\begin{proof}[Proof of Theorem~\ref{thm:main}]
  The case $v=0$ is immediate.
  For $v\ne0$, the coercivity bound~\eqref{eq:gradient-energy-lower-bound}
  ensures that $\mathcal LW\ne0$.
  Combining this bound with the gradient interpolation
  inequality~\eqref{eq:gradient-variance}
  and the Laplacian image upper bound~\eqref{eq:gram-operator-bound} gives
  \begin{equation}\label{eq:variance-lower-bound}
    \operatorname{Var}_\rho(W)
    \ge\frac{\langle W,\mathcal LW\rangle_G^2}{\norm{\mathcal LW}_G^2}
    \ge e^{-O(1+\beta)}\norm{v}_2^2.
  \end{equation}
  Here we absorbed the polynomial temperature dependence of the Laplacian
  image upper bound into the exponential.
  To apply Lemma~\ref{lem:variance-bkm}, normalize the variance by setting
  $x=\operatorname{Var}_\rho(W)/\norm{v}_2^2\ge e^{-O(1+\beta)}>0$.
  For fixed $\beta$, the scalar function
  $x\mapsto x^2/(x+2\beta\kappa^2gq)$ is increasing on $(0,\infty)$.
  Consequently, we conclude from Lemma~\ref{lem:variance-bkm} that
  \begin{equation*}
    \frac{v^\top\nabla_\mu^2\log Z_\beta(\mu)\,v}{\beta^2\norm{v}_2^2}
    =\frac{\mathsf B_\rho(W_0)}{\norm{v}_2^2}
    \ge\frac{x^2}{x+2\beta\kappa^2gq}
    \ge e^{-O(1+\beta)}.
  \end{equation*}
  In the last step, the denominator contributes at most another
  exponential factor.
  Since the preceding estimate holds for every $v\ne0$, it follows that
  \begin{equation}\label{eq:hessian-lower-bound}
    \nabla_\mu^2\log Z_\beta(\mu)\succeq \beta^2e^{-O(1+\beta)}I_m.
  \end{equation}
\end{proof}

\section{Implications for quantum information and Hamiltonian learning}%
\label{sec:applications}

Theorem~\ref{thm:main} and the variance lower
bound~\eqref{eq:variance-lower-bound} yield both structural consequences
in quantum information geometry and quantitative improvements for
maximum-entropy inference.
We first establish volume-independent bounds on quantum relative entropy,
global stability of the inverse Gibbs expectation map, and the symmetric
logarithmic derivative (SLD) quantum Fisher information.
We then apply the strong convexity bound to the maximum-entropy Hamiltonian
learner of~\cite{AAKS} and show that its copy complexity is optimal in
$m$ and $\epsilon$ at fixed temperature and confidence.
Finally, we sharpen the local convergence analysis of quantum iterative
scaling and gradient descent in~\cite[Theorem~4.4]{GJW}.

\subsection{Quantum relative entropy and inverse Gibbs-map stability}%
\label{sec:info-geometry}

Let
\begin{equation}\label{eq:admissible-domain}
  \mathcal M_g
  =\left\{\mu\in\mathbb R^m:
    \sup_{i\in\Lambda}\sum_{a:i\in S_a}|\mu_a|\le g\right\}
\end{equation}
be the admissible domain of interaction coefficients defined
by~\eqref{eq:interaction-strength}.
By the triangle inequality, $\mathcal M_g$ is convex, so for any
$\mu,\nu\in\mathcal M_g$ the connecting line segment
$\mu(t)=\mu+t(\nu-\mu)$ ($t\in[0,1]$) remains in $\mathcal M_g$.
Recall that the quantum relative entropy between two faithful states is
$D(\rho_\mu\|\rho_\nu)=\operatorname{Tr}(\rho_\mu(\log\rho_\mu-\log\rho_\nu))$.
Because $\rho_\mu$ is a Gibbs exponential family with
$\nabla_\mu\log Z_\beta(\mu)=-\beta e(\mu)$, where
$e(\mu)={(\operatorname{Tr}(\rho_\mu E_a))}_{a=1}^m\in\mathbb R^m$ is the
vector of local expectations, $D(\rho_\mu\|\rho_\nu)$ coincides with the
Bregman divergence of $\log Z_\beta$.
Integrating Theorem~\ref{thm:main} along the connecting segment yields
quantitative separation in relative entropy and global inverse stability.

\begin{corollary}[Relative entropy between quantum Gibbs states]%
  \label{cor:relative-entropy}
  For the local Hamiltonian model of Section~\ref{sec:model}, let
  $\beta>0$ and let $\mu,\nu\in\mathcal M_g$.
  Then
  \begin{equation}\label{eq:relative-entropy-lower-bound}
    D(\rho_\mu\|\rho_\nu)
    \ge\frac{\beta^2}{2}e^{-O(1+\beta)}\norm{\mu-\nu}_2^2.
  \end{equation}
\end{corollary}
\begin{proof}
  Using $\log\rho_\mu=-\beta H(\mu)-(\log Z_\beta(\mu))I$, the
  relative entropy expands as
  \begin{equation}\label{eq:bregman-identity}
    \begin{aligned}
      D(\rho_\mu\|\rho_\nu)
      &=\log Z_\beta(\nu)-\log Z_\beta(\mu)
        -\beta\sum_{a=1}^m(\mu_a-\nu_a)\operatorname{Tr}(\rho_\mu E_a)\\
      &=\log Z_\beta(\nu)-\log Z_\beta(\mu)
        -\bigl\langle\nabla_\mu\log Z_\beta(\mu),\nu-\mu\bigr\rangle.
    \end{aligned}
  \end{equation}
  To estimate the right-hand side, restrict $\log Z_\beta$ to the segment
  $\gamma(t)=\mu+t(\nu-\mu)$, $t\in[0,1]$, by setting
  $\phi(t)=\log Z_\beta(\gamma(t))$.
  Since $Z_\beta$ is a positive smooth function of the coefficients,
  $\phi$ is smooth.
  By the chain rule,
  \begin{equation*}
    \phi'(0)=\bigl\langle\nabla_\mu\log Z_\beta(\mu),\nu-\mu\bigr\rangle,
    \qquad
    \phi''(t)={(\nu-\mu)}^\top\nabla_\mu^2\log Z_\beta(\gamma(t))\,(\nu-\mu).
  \end{equation*}
  Taylor's theorem with integral remainder states that
  $\phi(1)=\phi(0)+\phi'(0)+\int_0^1(1-t)\phi''(t)\,dt$.
  Since the right-hand side of~\eqref{eq:bregman-identity} equals
  $\phi(1)-\phi(0)-\phi'(0)$, we obtain
  \begin{equation}\label{eq:bregman-taylor}
    D(\rho_\mu\|\rho_\nu)
    =\int_0^1(1-t)\,{(\nu-\mu)}^\top
      \nabla_\mu^2\log Z_\beta(\gamma(t))\,(\nu-\mu)\,dt.
  \end{equation}
  Since $\mathcal M_g$ is convex, $\gamma(t)\in\mathcal M_g$ for every
  $t\in[0,1]$, so Theorem~\ref{thm:main} and~\eqref{eq:hessian-lower-bound}
  lower-bound the quadratic form uniformly by
  \begin{equation*}
    \beta^2e^{-O(1+\beta)}\norm{\mu-\nu}_2^2.
  \end{equation*}
  Integrating $\int_0^1(1-t)\,dt=1/2$
  proves~\eqref{eq:relative-entropy-lower-bound}.
\end{proof}

Summing~\eqref{eq:bregman-identity} for the two orderings of $\mu$ and
$\nu$ immediately yields global Lipschitz stability of the inverse
expectation map.

\begin{corollary}[Global stability of the inverse Gibbs expectation map]%
  \label{cor:inverse-stability}
  Under the assumptions of Corollary~\ref{cor:relative-entropy}, the
  expectation map $e(\mu)={(\operatorname{Tr}(\rho_\mu E_a))}_{a=1}^m$
  satisfies
  \begin{equation}\label{eq:inverse-lipschitz}
    \norm{\mu-\nu}_2
    \le\frac{e^{O(1+\beta)}}{\beta}\norm{e(\mu)-e(\nu)}_2.
  \end{equation}
  In particular, $e$ is injective on $\mathcal M_g$, and its inverse
  $e^{-1}$ on $e(\mathcal M_g)$ is globally Lipschitz in Euclidean norm
  with a volume-independent constant.
\end{corollary}
\begin{proof}
  Adding~\eqref{eq:bregman-identity} to the same identity with $\mu$ and
  $\nu$ exchanged cancels the log-partition terms and yields
  \begin{equation}\label{eq:symmetrized-bregman}
    D(\rho_\mu\|\rho_\nu)+D(\rho_\nu\|\rho_\mu)
    =-\beta\langle\mu-\nu,e(\mu)-e(\nu)\rangle
    \le\beta\norm{\mu-\nu}_2\norm{e(\mu)-e(\nu)}_2.
  \end{equation}
  Combining this upper bound with
  twice~\eqref{eq:relative-entropy-lower-bound} gives
  \begin{equation*}
    \beta^2e^{-O(1+\beta)}\norm{\mu-\nu}_2^2
    \le\beta\norm{\mu-\nu}_2\norm{e(\mu)-e(\nu)}_2.
  \end{equation*}
  Dividing by $\beta^2\norm{\mu-\nu}_2$ (the case $\mu=\nu$
  is immediate) and absorbing the exponential factor
  proves~\eqref{eq:inverse-lipschitz}.
\end{proof}

Corollary~\ref{cor:inverse-stability} is an algorithm-independent
structural property of the Gibbs map.
Whenever any estimation procedure produces coefficients
$\widehat\mu\in\mathcal M_g$ whose Gibbs state reproduces the local
expectations $e(\mu)$ to Euclidean error $\delta$, the parameter error
$\norm{\widehat\mu-\mu}_2$ is automatically bounded by
$\beta^{-1}e^{O(1+\beta)}\delta$.

\subsection{Symmetric logarithmic derivative quantum Fisher information}%
\label{sec:sld-qfi}

The Hessian $\nabla_\mu^2\log Z_\beta(\mu)$ equals the BKM information
metric on the Gibbs family~\cite{PT93}.
In quantum metrology and estimation, sensitivity to perturbations of the
state $\rho_\mu$ is governed by the symmetric logarithmic derivative
(SLD) quantum Fisher information
matrix $\mathcal I_{\SLD}(\mu)$~\cite{PG,Jiang}.
Along a direction $v\in\mathbb R^m$, write
$\partial_v\rho_\mu=\left.\frac{d}{dt}\rho_{\mu+tv}\right|_{t=0}$.
Since $\rho=\rho_\mu$ is faithful, there is a unique Hermitian operator
$L_v$ solving the Lyapunov equation
$\partial_v\rho_\mu=\tfrac12(\rho L_v+L_v\rho)$, and the SLD quantum
Fisher information in direction $v$ is
\begin{equation}\label{eq:sld-definition}
  \mathcal I_{\SLD}(v)
  =v^\top\mathcal I_{\SLD}(\mu)v
  =\operatorname{Tr}(\rho L_v^2)
  =\operatorname{Tr}\bigl((\partial_v\rho_\mu)L_v\bigr).
\end{equation}
In the energy eigenbasis $\rho|j\rangle=p_j|j\rangle$, Duhamel's formula
gives ${(\partial_v\rho_\mu)}_{jk}=-\beta M_{\log}(p_j,p_k){(W_0)}_{jk}$,
where $M_{\log}(p,q)=(p-q)/(\log p-\log q)$ is the logarithmic mean
(with $M_{\log}(p,p)=p$) and $W=\sum_a v_a E_a$.
Using the standard eigenbasis representation of the
SLD~\cite[Eq.~(2.14)]{Jiang}, we obtain
\begin{equation}\label{eq:sld-eigenbasis}
  \mathcal I_{\SLD}(v)
  =\beta^2\sum_{j,k}\frac{{M_{\log}(p_j,p_k)}^2}{(p_j+p_k)/2}
    |{(W_0)}_{jk}|^2.
\end{equation}
Because $M_{\log}(p,q)\le(p+q)/2$, we always have
$\mathcal I_{\SLD}(\mu)\preceq\nabla_\mu^2\log Z_\beta(\mu)$.
Indeed, in Petz's classification of monotone metrics~\cite{PG},
$\mathcal I_{\SLD}(\mu)$ is the minimal monotone quantum Fisher
information metric, so lower-bounding $\mathcal I_{\SLD}(\mu)$
is strictly stronger than lower-bounding the BKM metric.

The low-temperature behavior of the smallest SLD information eigenvalue
has recently been characterized for fixed finite-dimensional Hamiltonians
with a unique ground state~\cite{Far26}. Here we seek a lower bound that
is uniform in the system size and valid irrespective of ground-state
degeneracy.

For $v\ne0$, Cauchy--Schwarz gives
\begin{equation*}
  \mathcal I_{\SLD}(v)
  \ge \beta^2\frac{\mathsf B_\rho(W_0)^2}{\operatorname{Var}_\rho(W)}.
\end{equation*}
Without clustering, bounding the denominator from above can introduce
a factor of system size. Instead, applying Lemma~\ref{lem:variance-bkm}
to the numerator yields an increasing function of $\operatorname{Var}_\rho(W)$.
The variance lower bound~\eqref{eq:variance-lower-bound} then suffices.

\begin{proposition}[Volume-independent SLD quantum Fisher information]%
  \label{prop:sld-qfi}
  In the local Hamiltonian model of Section~\ref{sec:model}, for every
  $\beta>0$, every $\mu\in\mathcal M_g$, and every $v\in\mathbb R^m$, we have
  \begin{equation}\label{eq:sld-qfi-lower-bound}
    v^\top\mathcal I_{\SLD}(\mu)v
    \ge\beta^2e^{-O(1+\beta)}\norm{v}_2^2.
  \end{equation}
\end{proposition}
\begin{proof}
  The case $v=0$ is immediate, so assume $v\ne0$.
  Put $V=\operatorname{Var}_\rho(W)$ and $B=\mathsf B_\rho(W_0)$.
  By~\eqref{eq:variance-lower-bound},
  $V\ge e^{-O(1+\beta)}\norm{v}_2^2>0$.
  Consider the symmetric SLD inner product
  \begin{equation*}
    \langle X,Y\rangle_{\SLD}
    =\frac12\operatorname{Tr}\bigl(\rho(X^\dagger Y+YX^\dagger)\bigr).
  \end{equation*}
  For Hermitian $W_0$ and $L_v$, we have
  $\langle W_0,W_0\rangle_{\SLD}=V$,
  $\langle L_v,L_v\rangle_{\SLD}=\mathcal I_{\SLD}(v)$,
  and
  \begin{equation}\label{eq:sld-pairing}
    \langle L_v,W_0\rangle_{\SLD}
    =\operatorname{Tr}\!\left(\frac{\rho L_v+L_v\rho}{2}W_0\right)
    =\operatorname{Tr}\bigl((\partial_v\rho_\mu)W_0\bigr)
    =-\beta B.
  \end{equation}
  Cauchy--Schwarz for $\langle\cdot,\cdot\rangle_{\SLD}$ (or
  equivalently in the eigenbasis~\eqref{eq:sld-eigenbasis}) yields
  \begin{equation}\label{eq:sld-cauchy-schwarz}
    \mathcal I_{\SLD}(v)\ge\beta^2\frac{B^2}{V}.
  \end{equation}
  Substituting Lemma~\ref{lem:variance-bkm}
  into~\eqref{eq:sld-cauchy-schwarz} cancels one factor of $V$ and gives
  \begin{equation}\label{eq:sld-variance-reduction}
    \mathcal I_{\SLD}(v)
    \ge\beta^2\frac{V^3}{{(V+2\beta\kappa^2gq\norm{v}_2^2)}^2}.
  \end{equation}
  Normalize by setting $x=V/\norm{v}_2^2$ and $a=2\beta\kappa^2gq>0$.
  The scalar function $h(x)=x^3/{(x+a)}^2$ has derivative
  $h'(x)=x^2(x+3a)/{(x+a)}^3>0$ for all $x>0$, so $h$ is strictly
  increasing on $(0,\infty)$.
  By~\eqref{eq:variance-lower-bound}, $x\ge e^{-O(1+\beta)}$.
  Monotonicity of $h$ therefore yields
  \begin{equation}\label{eq:sld-final-estimate}
    \begin{aligned}
      \frac{\mathcal I_{\SLD}(v)}{\beta^2\norm{v}_2^2}
      &\ge\frac{e^{-O(1+\beta)}}{{(1+2\beta\kappa^2gq)}^2}
      \ge e^{-O(1+\beta)},
    \end{aligned}
  \end{equation}
  where the last step uses $1+\beta\le e^{1+\beta}$ and
  ${(1+2\kappa^2gq)}^2\le e^{2(1+\beta)\log(1+2\kappa^2gq)}$.
\end{proof}

Because $\mathcal I_{\SLD}(\mu)$ is the minimal monotone metric,
Proposition~\ref{prop:sld-qfi} yields the same volume-independent lower
bound for every Petz monotone quantum Fisher information metric on the
Gibbs manifold.

For a unit vector $v$, consider estimating $t$ in the one-parameter family
$\rho_{\mu+tv}$ from $N$ independent copies.
At $t=0$, measuring the SLD $L_v$ on each copy allows a locally unbiased
estimator $\widehat t$ to attain the single-parameter quantum
Cram\'er--Rao bound~\cite[Sec.~5.1.1]{SYH}.
For this estimator, Proposition~\ref{prop:sld-qfi} gives
\begin{equation*}
  \operatorname{Var}_{t=0}(\widehat t)
  =\frac{1}{N\mathcal I_{\SLD}(v)}
  \le\frac{e^{O(1+\beta)}}{N\beta^2}.
\end{equation*}
For multiparameter estimation, incompatible measurements can prevent
simultaneous attainment of the SLD Cram\'er--Rao bound in all directions.

\subsection{Sample complexity of maximum-entropy Hamiltonian learning}%
\label{sec:application-aaks}

Hamiltonian learning from Gibbs states asks for the unknown coefficients
$\mu$ of a known interaction family, given copies of $\rho_\mu$ at known
inverse temperature $\beta$.
Anshu, Arunachalam, Kuwahara, and
Soleimanifar~\cite[Supplementary Information, Definition~16]{AAKS}
relate this task to
maximum-entropy estimation, in which one estimates the local expectations
$e_a=\operatorname{Tr}(\rho_\mu E_a)$ and minimizes
$\log Z_\beta(\nu)+\beta\sum_a\nu_a\widehat e_a$ over the admissible
coefficient set.
With exact expectations, the target Gibbs state is the state of maximum
entropy consistent with them.
Combining their error bound with Theorem~\ref{thm:main} and estimating
the local expectations in Euclidean norm gives the following sample complexity.

\begin{corollary}[Sample complexity of Hamiltonian learning]%
  \label{cor:learning}
  Consider qubit Pauli interactions satisfying the assumptions of
  Section~\ref{sec:model}, with known interaction terms ${\{E_a\}}_{a=1}^m$
  and unknown coefficients $\mu\in{[-1,1]}^m$.
  For $0<\epsilon\le1$ and $0<p\le1/2$, the maximum-entropy estimator,
  using local Pauli measurements, attains
  $\norm{\widehat\mu-\mu}_2\le\epsilon$ with probability at least $1-p$ from
  \begin{equation}\label{eq:learning-sample-complexity}
    N=\frac{m e^{O(1+\beta)}}{\beta^2\epsilon^2}\log\frac1p
  \end{equation}
  copies.
  The estimator minimizes the maximum-entropy objective over the coefficient
  cube, on which Theorem~\ref{thm:main} applies with $g=q$ and $c_0=1$.
\end{corollary}
\begin{proof}
  By Theorem~\ref{thm:main}, $\nabla^2\log Z_\beta(\nu)\succeq\alpha I$
  throughout $[-1,1]^m$ with $\alpha=\beta^2e^{-O(1+\beta)}$.
  For any estimate $\widehat e$ of $e$, the argument
  in~\cite[Supplementary Information, proof of Theorem~17]{AAKS} gives
  \begin{equation*}
    \norm{\widehat\mu-\mu}_2
    \le\frac{2\beta}{\alpha}\norm{\widehat e-e}_2
    \le\frac{e^{O(1+\beta)}}{\beta}\norm{\widehat e-e}_2.
  \end{equation*}
  Anshu et al.~\cite[Supplementary Information, Corollary~19]{AAKS}
  control the errors in all coordinates simultaneously. We instead
  estimate $e$ directly in Euclidean norm.
  By~\cite[Supplementary Information, Eq.~(S5) and Lemmas~S1 and~S3]{HKP20},
  random local Pauli measurements on a single copy yield an unbiased
  estimator $X$ of $e$ satisfying
  \begin{equation*}
    \operatorname{Tr}(\operatorname{Cov}(X))
    =\sum_{a=1}^m\operatorname{Var}(X_a)\le 3^\kappa m.
  \end{equation*}
  Applying Minsker's geometric median-of-means estimator~\cite[Corollary~4.1,
  Eq.~(4.2)]{Minsker15} to $N$ independent copies of $X$, we obtain,
  with probability at least $1-p$,
  \begin{equation*}
    \norm{\widehat e-e}_2\le O\!\left(\sqrt{\frac{m\log(1/p)}{N}}\right).
  \end{equation*}
  Combining the two bounds proves~\eqref{eq:learning-sample-complexity}.
\end{proof}
At fixed temperature and confidence, the sample bound improves from
$O(m^3\log m/\epsilon^2)$ in~\cite[Supplementary Information, Eq.~(28)]{AAKS}
to $O(m/\epsilon^2)$. The volume-independent curvature bound removes
two powers of $m$, and estimating $e$ in Euclidean norm removes the
factor of $\log m$.

Haah, Kothari, and Tang~\cite[Theorem~5.5]{HKT} proved a worst-case lower
bound of $\Omega(m e^{2\beta}/(\beta^2\epsilon^2))$ copies for $\ell_2$
error $\epsilon$ at constant confidence, valid for every $\beta>0$ and
$0<\epsilon\le c\sqrt m$ for a sufficiently small constant $c>0$.
Their construction uses three Pauli terms per disjoint pair of qubits
and satisfies the assumptions of Corollary~\ref{cor:learning}.
At fixed temperature and confidence, the $O(m/\epsilon^2)$ upper bound
in Corollary~\ref{cor:learning} is worst-case optimal in $m$ and $\epsilon$
over the common error range $0<\epsilon\le\min\{1,c\sqrt m\}$.

\subsection{Local convergence of quantum iterative scaling and gradient
  descent}\label{sec:application-qis}

The preceding subsection addresses the sample complexity of
maximum-entropy Hamiltonian learning. Given the exact local expectations,
how quickly do iterative methods for maximum-entropy inference converge
near the target?
We consider quantum iterative scaling (QIS) and gradient descent (GD).
Following Gao, Ji, and Wei~\cite{GJW}, define
\begin{equation*}
  A_a=\frac{I+E_a}{2m},\qquad
  \Phi(\lambda)=\log\operatorname{Tr}\exp\left(\sum_a\lambda_a A_a\right).
\end{equation*}
The target Gibbs state $\rho_\mu$ corresponds to $\lambda^*=-2m\beta\mu$.
Both methods update each coefficient $\lambda_a$ by comparing the
current expectation $\partial_{\lambda_a}\Phi(\lambda)$ with the target
expectation $\operatorname{Tr}(\rho_\mu A_a)$. QIS adds the logarithm
of the ratio of the target to the current expectation, while GD adds
their difference (target minus current) multiplied by the step
size~\cite[Algorithms~1 and~2]{GJW}.

Gao, Ji, and Wei~\cite[Theorem~4.4]{GJW} established local geometric
convergence of both methods using the strong convexity bound of
Anshu et al.~\cite{AAKS}. We sharpen their convergence guarantees by
applying Theorem~\ref{thm:main} in the same argument, keeping both
algorithms unchanged.

\begin{corollary}[Improved local convergence rates]\label{cor:qis-rate}
  Under the assumptions of Theorem~\ref{thm:main}, consider maximum-entropy
  inference with observables $A_a$ and target expectations
  $\operatorname{Tr}(\rho_\mu A_a)$. Both QIS and GD (with GD step size
  $\eta=m$) converge locally geometrically to $\lambda^*$ with a
  convergence factor of at most
  \begin{equation}\label{eq:qis-rate}
    1-\frac{e^{-O(1+\beta)}}{m}.
  \end{equation}
\end{corollary}
\begin{proof}
  The change of coordinates and Theorem~\ref{thm:main} give
  \begin{equation*}
    \nabla^2\Phi(\lambda^*)
    =\frac{1}{4m^2\beta^2}\nabla_\mu^2\log Z_\beta(\mu)
    \succeq\frac{e^{-O(1+\beta)}}{4m^2}I.
  \end{equation*}
  The argument in~\cite[proof of Theorem~4.4]{GJW} bounds the spectral
  radius of update Jacobians at $\lambda^*$ by
  \begin{equation*}
    1-m\lambda_{\min}\bigl(\nabla^2\Phi(\lambda^*)\bigr)
    \le 1-\frac{e^{-O(1+\beta)}}{4m}.
  \end{equation*}
  The local convergence rate follows from Ostrowski's
  theorem~\cite[Theorem~B.1]{GJW}.
\end{proof}

At fixed temperature, the guaranteed contraction gap improves from
$\Omega(m^{-2})$ in~\cite[Theorem~4.4]{GJW} to $\Omega(m^{-1})$.
For example, a local convergence factor
$1-e^{-O(1+\beta)}/(8m)$ is admissible.
Once in a suitable local neighborhood, reducing the error by a factor
$\epsilon$ therefore takes
$m e^{O(1+\beta)}\log(1/\epsilon)$ iterations,
with the norm and neighborhood supplied by the local fixed-point theorem.
This improves the local iteration bound by a factor of $m$.

\section{Discussion and outlook}\label{sec:scope}
We have established volume-independent strong convexity of the quantum
log-partition function for finite-range noncommuting spin Hamiltonians on
fixed-dimensional lattices at every positive temperature.
Physically, this result sets a uniform positive floor on the static
susceptibility matrix across all normalized interaction-coefficient
directions, ensuring that large system size cannot induce arbitrarily
weak linear thermal response even in regimes with long-range
correlations.
From this single structural property follow volume-independent lower
bounds on quantum relative entropy and the minimal monotone quantum
Fisher information, global Lipschitz stability of the inverse Gibbs
expectation map, linear-in-$m$ copy complexity for maximum-entropy
Hamiltonian learning at fixed temperature, and sharpened local
contraction factors for quantum iterative scaling and gradient descent.

At the methodological level, the gradient interpolation framework
suggests a general route to collective fluctuation bounds in quantum
many-body systems.
Its two inputs can be adapted independently.
Local coercivity tests determine which perturbation directions are
detected, while the bound on the Laplacian images determines how these tests
combine across space without relying on correlation decay.
This separation may be useful for susceptibility bounds and parameter
identifiability in other families of equilibrium states, including
general bounded-degree interaction graphs and algebraically decaying
long-range interactions for which spatial truncation errors remain
summable.

The quasi-local commutator gradient structure offers a second direction,
providing a spatially local differential calculus in the Gibbs-weighted
GNS inner product.
Having quasi-local gradients together with exact quasi-local GNS adjoints
makes it possible to organize integration by parts while tracking spatial
support.
We expect this structure to be useful for Gibbs-weighted functional
inequalities and for comparing local gradient energies with Dirichlet
forms of thermalizing dynamics.
Because our Laplacian achieves exact GNS self-adjointness and
quasi-locality by dispensing with complete positivity, an open question
is how closely this filtered gradient calculus can be connected to
completely positive, quasi-local KMS-detailed-balanced Gibbs
samplers~\cite{CKBG,CKG,DLL} and to noncommutative optimal-transport
constructions adapted to interacting Gibbs states.

\section*{AI Use Disclosure}
The authors used large language models as AI-assisted research and writing
tools throughout the preparation of this manuscript.
These tools were used to help brainstorm ideas and explore proof strategies.
Portions of the manuscript text were redrafted or modified with AI assistance
across all sections.
All final mathematical claims, algorithms, proofs, citations, and wording were
reviewed, edited, and validated by the authors.
The authors assume responsibility for all content of the paper.

\newpage
\begingroup
\interlinepenalty=10000
\bibliographystyle{unsrtnat}
\bibliography{references}
\endgroup
\end{document}